\pdfoutput=1
\documentclass[11pt,reqno,preprint]{article}
\usepackage{jheppub,epsfig,amssymb,amsmath,mathrsfs,hyperref}
\usepackage{multirow,bbm}
\usepackage[makeroom]{cancel}

\def\be{\begin{equation}}
\def\ee{\end{equation}}
\def\ba{\begin{eqnarray}}
\def\ea{\end{eqnarray}}
\newcommand{\bea}{\begin{eqnarray}}
\newcommand{\eea}{\end{eqnarray}}
\newcommand{\nn}{\nonumber}

\def\z#1{\zeta_{#1}}

\def\Li{\textrm{Li}}

\def\e{\epsilon}

\newcommand{\del}{\partial}

\def\sect#1{section~{\ref{#1}}}
\def\eqn#1{eq.~(\ref{#1})}

\def\eqns#1#2{eqs.~(\ref{#1}) and~(\ref{#2})}

\def\eqn#1{eq.~(\ref{#1})}
\def\eqns#1#2{eqs.~(\ref{#1}) and~(\ref{#2})}

\newcommand{\fwboxL}[2]{\text{\makebox[#1][l]{$#2$}}}

\def\lr{\leftrightarrow}
\def\RR{\mathcal{R}}
\def\EE{\mathcal{E}}
\def\HH{\mathcal{H}}
\def\Hhex{{\cal H}^{\rm hex}}
\def\Et{\tilde{E}}
\def\Ut{\tilde{U}}
\def\Vt{\tilde{V}}
\def\Wt{\tilde{W}}

\def\Gcusp{\Gamma_{\rm cusp}}

\newcommand{\cH}{\begin{cal}H\end{cal}}

\newcommand{\cL}{\begin{cal}L\end{cal}}

\newcommand{\cN}{\begin{cal}N\end{cal}}

\newcommand{\cP}{\begin{cal}P\end{cal}}

\def\blue#1{{\color{blue}#1}}
\def\green#1{{\color{green}#1}}
\def\red#1{{\color{red}#1}}

\title{The Seven-Loop Six-Gluon NMHV Amplitude in Planar ${\cal N}=4$
Super-Yang-Mills Theory}

\author{Lance~J.~Dixon$^{1}$}
\author{and Falko Dulat$^{1}$}

\affiliation{$^1$ SLAC National Accelerator Laboratory,
Stanford University, Stanford, CA 94309, USA}

\abstract{We compute the six-particle next-to-maximally-helicity-violating
(NMHV) amplitude in planar maximally supersymmetric Yang-Mills theory at
seven loops. We make use of the same hexagon function bootstrap,
exploiting the extended Steinmann relations and a cosmic Galois coaction
principle, that was used earlier to compute the seven-loop MHV amplitude
and lower-loop amplitudes.  We determine the amplitude in cosmic normalization at the level of its weight-11 triple coproducts through the strict collinear and multi-Regge limits and check it against the near-collinear OPE and factorization limits. We analyze the multi-final entry relations and structure of the hexagon-function space.   We study the amplitudes at the origin and present numerical results on particular lines in the Euclidean region.}

\emailAdd{lance@slac.stanford.edu}\emailAdd{falko.dulat@gmail.com}

\preprint{ \begin{flushright} SLAC--PUB--17551 \end{flushright}}

\begin{document}
\hypersetup{pageanchor=false}
\maketitle
\hypersetup{pageanchor=true}

\section{Introduction}
\label{sec:intro}

The planar (large $N_c$) limit of $\mathcal{N}=4$ super-Yang-Mills theory (SYM) is the prototype conformal field theory in the Anti-de-Sitter/conformal field theory (AdS/CFT) duality.
It has played a key role in developing modern scattering amplitude methods~\cite{Bern:1994zx}. The planar limit leads to quantum integrability~\cite{Beisert:2010jr}, which gives rise to the quantum spectral curve~\cite{Gromov:2013pga}, the duality of amplitudes and Wilson loops and dual conformal invariance~\cite{Alday:2007hr,Drummond:2007aua,Brandhuber:2007yx,Alday:2007he,Drummond:2006rz,Bern:2006ew,Bern:2007ct,Bern:2008ap,Drummond:2008aq,Drummond:2008vq}, and the pentagon operator product expansion (OPE) for Wilson loops~\cite{Basso:2013vsa,Basso:2013aha,Basso:2014koa,Basso:2014hfa}.  While scattering amplitudes are dual to closed light-like polygonal Wilson loops, form factors -- matrix elements containing a local operator in addition to scattering states -- can be dual to polygonal Wilson loops in a periodic space~\cite{Brandhuber:2010ad}.  The generalization of the OPE approach to form factors is called the FFOPE~\cite{Sever:2020jjx,Sever:2021nsq,Sever:2021xga,Basso:2023bwv}.

On-shell scattering amplitudes and form factors possess severe infrared divergences at high loop orders.  Fortunately, in planar $\mathcal{N}=4$ SYM they have a simple structure that is understood to all orders, and the divergences can be removed easily, either by dividing by a BDS(-like) ansatz~\cite{Bern:2005iz,Alday:2009dv,Dixon:2015iva,Caron-Huot:2016owq}, or in the dual Wilson loop language by ``framing'' the Wilson loop (taking ratios of related Wilson loops)~\cite{Basso:2013vsa}.  For simple processes, the $\mathcal{N}=4$ answer is a polylogarithmic function of weight $2L$ at loop order $L$.  Such functions have {\it symbols}~\cite{Goncharov:2010jf}; the symbol is the maximal iteration of the Hopf algebra associated with generalized polylogarithms. The symbol reduces a function to a tensor whose indices are associated with logarithms whose arguments are called the symbol {\it alphabet}.  Due to dual conformal invariance, the simplest scattering amplitudes with nontrivial kinematic dependence have six external states.  They depend on three independent variables, the dual conformal cross ratios $u,v,w$.  The symbol alphabet in this case has nine letters~\cite{Goncharov:2010jf}.   The form factors with the simplest nontrivial kinematic dependence have three external states.  The simplest operator to consider is the chiral stress energy tensor, which can be represented by the gluonic operator ${\rm tr} G_{\mu\nu\,{\rm SD}} G_{\rm SD}^{\mu\nu}$, where SD stands for self-dual.  Alternatively, it can be represented by a suitable scalar operator, called ${\rm tr} \phi^2$. The symbol alphabet for the three-point form factor of ${\rm tr} \phi^2$ has six letters~\cite{Brandhuber:2012vm}.  

Remarkably, one of the six-point amplitudes, the maximally-helicity violating (MHV) configuration, is related to this three-point form factor through an operation involving the antipode of the Hopf algebra called antipodal duality (AD)~\cite{Dixon:2021tdw}.  This duality can also be understood as a limit of antipodal {\it self}-duality (ASD)~\cite{Dixon:2022xqh} for a four-point form factor of ${\rm tr} \phi^2$.  ASD maps the four-point form factor back into itself at a different kinematic point. The physical reasons underlying this ASD are still mysterious, although a recent interpretation of the ASD kinematic map in terms of cluster algebra mutations~\cite{He:2026kdq} may shed some light.  To date, this four-point form factor is the only known example of ASD in planar ${\cal N}=4$ SYM.  On the other hand, the strong deformation of planar ${\cal N}=4$ SYM called fishnet theory~\cite{Gurdogan:2015csr,Caetano:2016ydc}, which preserves integrability, provides additional examples of quantities possessing ASD~\cite{Dixon:2025zwj,DDFMToAppear}.

Using the symbol alphabet from ref.~\cite{Goncharov:2010jf}, spaces of {\it hexagon} symbols and functions have been constructed, and the unique multi-loop amplitudes have been determined, at full function level, using the OPE and other constraints, in the hexagon version of the {\it amplitude bootstrap} program~\cite{Dixon:2011pw,Dixon:2011nj,Dixon:2014iba,Dixon:2015iva,Caron-Huot:2016owq}. 
The heptagon version of this bootstrap has been pushed to five loops at symbol level, for both MHV and NMHV seven-point amplitudes~\cite{Drummond:2014ffa,Dixon:2016nkn,Drummond:2018caf,He:2025tyv}.

The essence of the amplitude bootstrap is to construct an ansatz for the amplitude (or form factor) ${\cal A}$ as a linear combination of known functions $f_i$ with  unknown coefficients $c_i$, ${\cal A} = \sum_i c_i f_i$.  Then constraints are applied, usually from various known limits of the amplitude.  It is then a linear algebra problem to solve for the $c_i$.  See ref.~\cite{Caron-Huot:2020bkp} for a brief review.  
In particular, the MHV six-point amplitude was computed to seven loops, and the other six-point helicity configuration, next-to-MHV (NMHV) was computed to six loops in 2019~\cite{Caron-Huot:2019vjl}.  With the help of AD, and knowledge of the three-point form factor of ${\rm tr} \phi^2$ to eight loops~\cite{Dixon:2020bbt,Dixon:2022rse}, the MHV six-point amplitude was computed to eight loops in 2023~\cite{Dixon:2023kop}.  Very recently, the MHV six-point amplitude was computed to nine loops by Claude (Anthropic)~\cite{Anthropic9loops}, and the symbol at the same order was obtained independently~\cite{Song9Loops}.

The purpose of this paper is to compute the NMHV six-point amplitude at seven loops at full function level.
We will use the hexagon function space through weight 11 whose construction was described in refs.~\cite{Caron-Huot:2019vjl,Caron-Huot:2019bsq}.  This space was also used for the 8 and 9 loop MHV computations in refs.~\cite{Dixon:2023kop,Anthropic9loops}.  The seven-loop NMHV amplitude involves two weight 14 transcendental functions called $E^{(7)}$ and $\tilde{E}^{(7)}$.  We will describe them in terms of the weight-11 function space and weight 11 triple coproducts, that is, the $\{11,1,1,1\}$ part of the Hopf algebra, corresponding roughly to the third derivatives of the functions.  
We first determine these triple coproducts using the various constraints.  In earlier work, the OPE~\cite{Basso:2013vsa,Basso:2013aha,Basso:2014koa} boundary condition played a key role in fixing the last unknown parameters $c_i$. In this work, we do not need the OPE or near-collinear limit as an input; instead we will rely on the limit of multi-Regge kinematics (MRK), in particular the analytically continued flux-tube predictions of ref.~\cite{Basso:2014pla}. The OPE then serves as a check.

Since we provide the answer in terms of the weight-11 triple coproducts, we also specify boundary conditions at one point, $(u,v,w)=(1,1,1)$, for the weight-12 double coproducts, the weight-13 single coproducts, and the two weight-14 functions.  This specifies the full functions through derivatives and boundary conditions.  We then integrate up the function on ``simple'' lines, often in terms of 2-letter generalized polylogarithms, or harmonic polylogarithms (HPLs)~\cite{Remiddi:1999ew}. We check the results against the collinear OPE and factorization limits and on the simple lines.

This paper is organized as follows:
In section 2 we review the hexagon function space definitions and the coproduct formalism. In section 3 we describe the new cosmic normalization and its impact on the size of the hexagon function space, before reviewing the structure of the NMHV amplitude in section 4. Then we construct the seven-loop ansatz in section 5 and fix it using strict-collinear and MRK limits. In section 6 we collect relations between the final entries of the MHV and NMHV amplitudes and we decompose the amplitude by parity in section 7. We study the value of the amplitude near $(u,v,w)=(1,1,1)$ in section 8, and around the origin and along the simple lines in section 9, before concluding in section 10.

We provide the following ancillary files along with this paper: 
{\tt MRKSigmaSigmat.txt} gives the perturbative coefficients of the amplitude in the MRK limit through seven loops for NMHV, and eight loops for MHV.
{\tt R1111\_L7.txt} provides the $TF$ and $T/F$ terms in the near-collinear (OPE) limit of the NMHV ratio function at 7 loops.

The core results of this paper are
the ancillary files \texttt{EZ7IndepTripleCoproducts.txt} and \texttt{NMHVTripleEquations.txt}, which together provide all the $\{11,1,1,1\}$ triple coproducts of
the seven-loop NMHV functions $E$ and $\tilde E$.
The file \texttt{EZMHVNMHV\_Y.txt} give all the lower-loop MHV and NMHV amplitudes (through six loops) in the new cosmic normalization.

The file {\tt EZsmallercoproductspace.txt} provides information about the smaller space of hexagon functions that is a feature of the new cosmic normalization.
{\tt MHVNMHVValuesAt111.txt} gives the values of the MHV and NMHV amplitudes at the point $(u,v,w)=(1,1,1)$.
The files {\tt MHVNMHVDoubleCoproductsAt111.txt} and {\tt MHVNMHVTripleCoproductsAt111.txt} provide the double and triple coproducts, respectively, at this point.
The values of the ratio function at the origin are given in {\tt VVtorigin.txt}.
The values of the MHV and NMHV amplitudes on lines where they degenerate to HPLs are provided in {\tt EZMHVg\_uu1\_lin.txt}, {\tt EZg\_uu1\_u1u\_lin.txt} and {\tt EZEZtg\_u11\_1u1\_lin.txt}.  
All these ancillary files are hosted at~\cite{CosmicWebsite_NEW}.

\section{Hexagon function review}
\label{sec:hexreview}

The coefficients in the perturbative expansion of six-point scattering
amplitudes in planar ${\cal N}=4$ SYM are hexagon
functions~\cite{Dixon:2013eka,Caron-Huot:2019vjl,Caron-Huot:2019bsq},
a particular case of multiple polylogarithms
(MPLs)~\cite{Chen,G91b,Goncharov:1998kja,Remiddi:1999ew,Borwein:1999js,%
  Moch:2001zr},
or iterated integrals over logarithmic kernels.
MPLs can be defined iteratively by
\be \label{eq:G_func_def}
G_{a_1,\dots, a_n}(z)
= \int_0^z \frac{dt}{t-a_1} G_{a_2,\dots, a_n}(t)\,,
\qquad G_{\fwboxL{27pt}{{\underbrace{0,\dots,0}_{p}}}}(z) = \frac{\ln^p z}{p!} \, , 
\ee
with the empty-list initial value $G(z)\equiv1$.  The \emph{weight} of $G_{a_1,\dots, a_n}(z)$ is the
number of integrations $n$.

The differential of any such function $F$ has the form
\be \label{eq:A_differential}
d F
= \sum_{s_k \in {\cal L}} F^{s_k} \ d \ln s_k \, ,
\ee
where the \emph{symbol letters} $s_k$ belong to the \emph{alphabet} ${\cal L}$,
and the \emph{first coproduct} $F^{s_k}$ is also an iterated integral
with weight one lower than $F$.
For hexagon functions, the alphabet has nine letters:
\be
{\cal L}_\text{hex} =
\left\{u, v, w, 1-u, 1-v, 1-w, y_u, y_v, y_w \right\} \,,
\label{hex_letters} 
\ee
where $u,v,w$ are dual conformal cross ratios (see \eqn{uvw_def}),
and the parity-odd letters
\be
y_u = \frac{u-z_+}{u-z_-}\,, \qquad y_v = \frac{v-z_+}{v-z_-}\,,
\qquad y_w = \frac{w - z_+}{w - z_-}\, ,
\label{yfromu}
\ee
are defined in terms of
\be
z_\pm = \frac{1}{2}\Bigl[-1+u+v+w \pm \sqrt{\Delta}\Bigr],
\qquad
\Delta = (1-u-v-w)^2 - 4 u v w .
\ee
The first six letters in~\eqn{hex_letters} are parity even.
The dihedral symmetry group $D_6$ contains an $S_3$ permuting
$(u_1,u_2,u_3)\equiv(u,v,w)$ and $(y_1,y_2,y_3)\equiv(y_u,y_v,y_w)$,
according to,
\bea
&\hbox{cycle:}\quad  u \to v \to w \to u,
  \quad y_u \to 1/y_v \to y_w \to 1/y_u,
\label{cycledef}\\
&\hbox{flip:}\quad u \lr v, \quad y_u \lr y_v,
\label{flipdef}
\eea
as well as the $Z_2$ parity transformation $u_i \lr u_i$, $y_i \lr 1/y_i$.

We will sometimes use the equivalent symbol alphabet,
\be
{\cal L}^{\prime}_\text{hex} =
\left\{a, b, c, m_u, m_v, m_w, y_u, y_v, y_w \right\} \,,
\label{hex_letters_abc_app}
\ee
which is related to the original alphabet ${\cal L_{\text{hex}}}$
by
\be
a = \frac{u}{vw} \,, \quad
b = \frac{v}{wu} \,, \quad
c = \frac{w}{uv} \,, \quad
m_u = \frac{1-u}{u} \,, \quad
m_v = \frac{1-v}{v} \,, \quad
m_w = \frac{1-w}{w} \,.
\label{abcdef}
\ee
This alphabet isolates the three independent three-particle Mandelstam
invariants $s_{i,i+1,i+2}$ in three different letters, $a$, $b$ and $c$,
making the Steinmann relations for three-particle invariants
more transparent.\footnote{In other recent
papers~\cite{Dixon:2022rse,Dixon:2023kop} the hexagon letters $a,b,c$
had hats added to them, in order to distinguish them from the letters
for a particular three-gluon form factor to which they are related by antipodal
duality~\cite{Dixon:2021tdw}. In this paper about the NMHV amplitude,
we will not discuss the three-gluon form factor,
and so we will omit the hats for economy of notation.}

MPLs are naturally equipped with a coaction
$\Delta$~\cite{Gonch2,Goncharov:2010jf,Brown:2011ik,Duhr:2012fh,%
Brown1102.1312,Brown:2015fyf} which maps weight $n$ functions to (sums of)
products of functions (roughly) of weight $(n-q)$ and $q$, for any integer $q$
between $0$ and $n$. (The right, or de Rham, side of the coaction is not truly a function, but always has a mod $i\pi$ ambiguity associated with it.)  The $q=1$ case, or $\{n-1,1\}$ component
of the coaction, is equivalent to
the total differential~\eqref{eq:A_differential}:
\be
dF = \sum_{s \in {\cal L}_\text{hex}} F^{s} \otimes d\ln s
\qquad \Leftrightarrow\qquad  
\Delta_{n-1,1} (F )
\ =\ \sum_{s \in {\cal L}_\text{hex}} F^{s} \otimes \ln s \,.
\ee
The map $\Delta_{\bullet,1}$ can be applied iteratively to each $F^s$, leading
to the \emph{second coproducts} $F^{s^\prime,s}$, etc.
Continuing on $n$ times, the weight $n$ polylogarithms entering $F$
are mapped to $n$-fold tensor products of logarithms,
the \emph{symbol} of $F$~\cite{Goncharov:2010jf}.
The arguments of the logarithms are the symbol alphabet.

The perturbative coefficients of the six-point amplitude at $L$ loops
can be expressed in terms of weight $2L$ polylogarithms.
However, it is not practical to write out such an expression explicitly
at high loop orders, because the number of functions required
grows by roughly a factor of 5 for each additional weight, and so the seven loop
results might require around a billion terms.  Instead, we use a nested
description, the coproduct formalism~\cite{Dixon:2013eka,Caron-Huot:2019bsq}.
This formalism describes the first derivative
of any function $F$ (which might be an amplitude or a basis function)
in terms of its first coproducts $F^s$.  Those functions are in turn
described by their first coproducts, and so on down to logarithms.
Let $F^{(n)}_{i_n}$, $i_n=1,2,\ldots, d_n$ denote a basis for the weight $n$
part of the space, which has dimension $d_n$.  Then the coproducts are
described by a $\mathbb{Q}$-valued three-index tensor $T$, with dimension
$d_n\times d_{n-1}\times |{\cal L}|$,
\be
\label{tensor_coproduct_single}
\Delta_{n-1,1} F^{(n)}_{i_n}
 = \sum_{i_{n-1},k} T^k_{i_n,i_{n-1}}F^{(n-1)}_{i_{n-1}} \otimes \ln s_k\,;
\ee
here $|{\cal L}_\text{hex}| = 9$.

In constructing $\Hhex$ we impose the extended Steinmann
relations~\cite{Caron-Huot:2016owq,Caron-Huot:2018dsv,Caron-Huot:2019bsq}, which
state that letter $a$ never appears next to letter $b$ in the symbol,
\begin{align} 
\cancel{\ldots \otimes a \otimes b \otimes \ldots},
\label{eq:ExtSteinmannab}
\end{align}
plus the five other conditions generated by the $S_3$ dihedral symmetry.  These conditions are effectively equivalent to cluster adjacency~\cite{Drummond:2017ssj,Drummond:2018dfd} for the ${\rm Gr}(4,6)$ or $A_3$ cluster algebra related to ${\cal L}'_{\rm hex}$.
In terms of double coproducts of functions $F$, the conditions are
\be
F^{a,b} = F^{b,c} = F^{c,a} = F^{b,a} = F^{c,b} = F^{a,c} = 0.
\label{ExtSF}
\ee
We impose this condition along with the equality of mixed partial
derivatives (integrability of the symbol), and the condition of physical
branch cuts, which forces the first entry to belong to $\{u,v,w\}$
(or equivalently $\{a,b,c\}$).
In addition, we only include constants (zeta values) as independent
functions when the amplitudes' coproducts dictate that.
As in refs.~\cite{Caron-Huot:2016owq,Caron-Huot:2019bsq},
this means that the only independent constants are
$\zeta_4$, $\zeta_6$, $\zeta_8$, etc.

Besides giving all the first derivatives of the hexagon functions through
the coproduct tensors $T$, we must also specify the values of the
basis functions at one point, as the constant of integration.
For hexagon functions, we use the base point $(u,v,w)=(1,1,1)$ in the
Euclidean region.  This point is dihedrally symmetric, all the functions
are finite there, and they all evaluate to multiple zeta values (MZVs).
The coproduct and base point data for $\Hhex$ through weight 11
are provided in the ancillary files for
refs.~\cite{Caron-Huot:2016owq,Caron-Huot:2019bsq},
which are stored at~\cite{CosmicWebsite_NEW}.

Once a loop amplitude has been uniquely determined, it is very useful
to compute the linear span of all of its first coproducts, then the span
of all of the first coproducts' coproducts, and so on.
If the amplitude is properly normalized,
then the true hexagon function space $\Hhex$
--- defined to be the enveloping space containing all of these coproducts,
to all loop orders --- will be as small as possible.
In the next section, we briefly describe what appears to be the optimal
normalization of the amplitude, which differs from the one in refs.~\cite{Caron-Huot:2019vjl,Caron-Huot:2019bsq}, but agrees with the one used later in ref.~\cite{Dixon:2023kop}.
This normalization leads to a space of functions $\Hhex$ which is the same as
before~\cite{Caron-Huot:2019vjl,Caron-Huot:2019bsq} through weight five,
but becomes somewhat smaller starting at weight six.

\section{The new cosmic normalization}
\label{sec:newcosmicnorm}

In this section, we discuss the proper normalization of
the six-point amplitude, focusing first on the MHV case,
but the same considerations will apply to the NMHV normalization as well.
Just as was done already in ref.~\cite{Dixon:2023kop}, we will redefine the ``cosmic'' normalization factor $\rho$ introduced in refs.~\cite{Caron-Huot:2019vjl,Caron-Huot:2019bsq}, in order to incorporate a new all-orders understanding of $\rho$ which comes from studying the behavior of the MHV amplitude at the
origin~\cite{Basso:2020xts}. We will also discuss some of the consequences of this new normalization for the size of the hexagon function space $\HH$, while saving a more detailed
discussion for section~\ref{sec:copparitylocking}.

Suitably normalized six-point amplitudes depend only on three
dual conformal cross ratios,
\be\label{uvw_def}
u = \frac{x_{13}^2\,x_{46}^2}{x_{14}^2\,x_{36}^2}\,, 
\qquad v = \frac{x_{24}^2\,x_{51}^2}{x_{25}^2\,x_{41}^2}\,, \qquad
w = \frac{x_{35}^2\,x_{62}^2}{x_{36}^2\,x_{52}^2}\,,
\ee
where
\be
x_{ij}^2 \equiv x_{ji}^2 \equiv  (x_i^\mu - x_j^\mu)^2 \equiv (p_i+p_{i+1}+\cdots+p_{j-1})^2
\label{xijdef}
\ee
are squared differences of dual coordinates, or sums of color-adjacent
momenta, and all indices are understood to be modulo 6.
Originally, this dual-conformal dependence was
captured by defining a remainder function $\RR$~\cite{Bern:2008ap}
via the ratio of the MHV amplitude to the BDS ansatz~\cite{Bern:2005iz},
\bea
\frac{{\cal A}_6^{\rm MHV}(x_{i,i+2}^2,x_{i,i+3}^2,\e)}
     {{\cal A}_6^{\rm BDS}(x_{i,i+2}^2,x_{i,i+3}^2,\e)}
\ \equiv\ \exp[ \RR(u,v,w) ] \,,
\label{Rdefn}
\eea
where $s_{i,i+1} = x_{i,i+2}^2$ are Mandelstam variables and
$\e = (4-D)/2$ is the dimensional regularization parameter.
The BDS ansatz contains all of the amplitude's infrared (IR) divergences.
It also includes the exponential of the full one-loop amplitude,
which allows it to incorporate the full collinear behavior of
${\cal A}_6^{\rm MHV}$, so that $\RR$ vanishes in all collinear limits.

However, the BDS ansatz depends on the three-particle Mandelstam invariants
$s_{i,i+1,i+2} = x_{i,i+3}^2$.  They enter ${\cal A}_6^{\rm BDS}$ through the finite, dual conformally
invariant part of the one-loop MHV amplitude, $\EE^{(1)}$:
\be
{\cal A}_6^{\rm BDS}(x_{i,i+2}^2,x_{i,i+3}^2,\e)\ =\ 
f(x_{i,i+2}^2,\e)
\times \exp\biggl[ \frac{1}{4} \Gcusp(g^2) \, \EE^{(1)}(u,v,w) \biggr] \,.
\label{BDSfromE1}
\ee
Here
\be
\EE^{(1)}(u,v,w) = \Li_2\Bigl(1-\frac{1}{u}\Bigr)
+ \Li_2\Bigl(1-\frac{1}{v}\Bigr) + \Li_2\Bigl(1-\frac{1}{w}\Bigr)\,.
\label{E1}
\ee
In terms of the large-$N$ coupling $g^2$ defined by
\be
g^2 = \frac{N g_{\rm YM}^2}{16\pi^2}\,,
\ee
the cusp anomalous dimension is~\cite{Beisert:2006ez}
\be
\frac14 \Gcusp(g^2)\ =\ g^2 - 2\,\zeta_2\,g^4 + 22\,\zeta_4\,g^6
- \Bigl[ 219\, \zeta_6 + 8 \, (\zeta_3)^2 \Bigr] \, g^8 + \cdots.
\label{Gcusp}
\ee
The function $f$ in \eqn{BDSfromE1}
contains all the IR divergences, but is minimal in
that it only depends on $x_{i,i+2}^2$.  (It is essentially the ``BDS-like''
ansatz~\cite{Alday:2009dv,Dixon:2015iva}.)

The full amplitude obeys the Steinmann relations~\cite{Steinmann,Steinmann2},
which forbid overlapping discontinuities in three-particle channels,
\be
{\rm Disc}_{x_{i,i+3}^2} \Bigl[ {\rm Disc}_{x_{i+1,i+4}^2} {\cal A}_6 \Bigr] = 0.
\label{SteinmannRel}
\ee
The one-loop amplitude has single discontinuities in each of the
three-particle invariants. For example,
\be
{\rm Disc}_{x_{14}^2} \EE^{(1)}\
\propto\ 2\pi i \ln\biggl[\frac{(1-u)(1-v)}{uv}\biggr]\,,
\label{EE1disc}
\ee
while the discontinuities in the other two three-particle invariants
are related by a cyclic permutation, $x_i\to x_{i+1}$.
The second three-particle discontinuity of $\EE^{(1)}$ vanishes,
because the argument of the logarithm in \eqn{EE1disc} goes to 1 when
$u,v,w \to \infty$.  However, its square does have a double discontinuity,
\be
{\rm Disc}_{x_{i,i+3}^2} \biggl[ {\rm Disc}_{x_{i+1,i+4}^2}
 \Bigl[ \EE^{(1)} \Bigr]^2 \biggr]
= 2 \, {\rm Disc}_{x_{i,i+3}^2} \EE^{(1)} \, {\rm Disc}_{x_{i+1,i+4}^2}  \EE^{(1)}
\neq 0.
\label{EE1sqddisc}
\ee
Therefore, the perturbative expansion of the 
exponential of $\EE^{(1)}$, i.e.~the BDS ansatz,
has overlapping discontinuities beyond one loop.
Dividing by ${\cal A}_6^{\rm BDS}$
introduces such overlapping discontinuities into $e^\RR$.
Further overlapping discontinuities arise when taking logarithms,
because products of lower-loop quantities appear, and so
\be
{\rm Disc}_{x_{i,i+3}^2} \Bigl[ {\rm Disc}_{x_{i+1,i+4}^2} \RR \Bigr] \neq 0.
\label{RRnoSteinmannRel}
\ee
Because of this failure to satisfy the Steinmann relations,
the remainder function $\RR$
does not live in the smallest possible function space.

In order to place the MHV amplitude into a dual conformally invariant,
Steinmann-satisfying subspace~\cite{Caron-Huot:2016owq},
one should divide it instead by the BDS-like ansatz,
\bea
\frac{{\cal A}_6^{\rm MHV}(x_{i,i+2}^2,x_{i,i+3}^2,\e)}
     {{\cal A}_6^{\rm BDS\text{-}like}(x_{i,i+2}^2,\e)}
\ \equiv\ \EE(u,v,w) \,.
\label{EEdefn}
\eea
The BDS-like ansatz omits $\EE^{(1)}$ from the one-loop amplitude
as it enters the BDS ansatz, resulting in the relation,
\be
{\cal A}_6^{\rm BDS\text{-}like}(x_{i,i+2}^2,\e)\ \equiv\ 
{\cal A}_6^{\rm BDS}(x_{i,i+2}^2,x_{i,i+3}^2,\e)
\times \rho(g^2) \times
\exp\biggl[ -\frac{1}{4} \Gcusp(g^2) \, \EE^{(1)}(u,v,w) \biggr] \,,
\label{BDSlikefromBDS}
\ee
where the constant $\rho(g^2)$ is totally independent of the kinematics.
Because ${\cal A}_6^{\rm BDS\text{-}like}$ only depends on
two-particle invariants, $\EE$ obeys the three-particle
Steinmann relations,
\be
{\rm Disc}_{x_{i,i+3}^2} \Bigl[ {\rm Disc}_{x_{i+1,i+4}^2} \EE \Bigr] = 0.
\label{EESteinmannRel}
\ee
The Steinmann requirement totally fixes the normalization of $\EE$
up to $\rho$.  Comparing \eqns{Rdefn}{EEdefn}, we find
\be
\EE =
\frac{\exp\biggl[ \frac{\Gcusp}{4} \EE^{(1)} + \RR \biggr]}
     {\rho} \,,  \qquad
     \RR = \ln [ \rho \, \EE ] - \frac{\Gcusp}{4} \EE^{(1)} \,,
\label{EZMHVtoR}
\ee
which relates the remainder function to $\EE$.

Given the polylogarithmic structure of the hexagon function space $\HH$,
the constant $\rho(g^2)$ can only be a multiple zeta value (MZV) at each
order in perturbation theory.  At symbol level, $\rho=1$.
In refs.~\cite{Caron-Huot:2019vjl,Caron-Huot:2019bsq} it was determined
that $\rho$ must be nontrivial, in order for the amplitudes to
fit into a space that obeys the coaction
principle~\cite{Schnetz:2013hqa,Brown:2015fyf,Panzer:2016snt,Schnetz:2017bko}.
With few additional assumptions, the form of this constant was
determined through seven loops~\cite{Caron-Huot:2019vjl,Caron-Huot:2019bsq}:
\bea
\rho^{\rm old}(g^2)
&=& 1 + 8 (\zeta_3)^2 \, g^6  - 160 \zeta_3 \zeta_5 \, g^8
+ \Bigl[ 1680 \zeta_3 \zeta_7 + 912 (\zeta_5)^2 - 32 \zeta_4 (\zeta_3)^2 \Bigr]
\, g^{10}
\nonumber\\
&&\null\hskip0.0cm
- \Bigl[ 18816 \zeta_3 \zeta_9 + 20832 \zeta_5 \zeta_7
  - 448 \zeta_4 \zeta_3 \zeta_5 - 400 \zeta_6 (\zeta_3)^2 \Bigr] \, g^{12}
\nonumber\\
&&\null\hskip0.0cm
+ \Bigl[ 221760 \zeta_3 \zeta_{11} + 247296 \zeta_5 \zeta_9 + 126240 (\zeta_7)^2
   - 3360 \zeta_4 \zeta_3 \zeta_7 - 1824 \zeta_4 (\zeta_5)^2
	\nonumber\\
&&\null\hskip0.7cm
 - 5440 \zeta_6 \zeta_3 \zeta_5 - 4480 \zeta_8 (\zeta_3)^2 \Bigr] \, g^{14}
\ +\ {\cal O}(g^{16}).
\label{oldrho}
\eea
However, the coaction acts trivially on powers of $\pi^2$, or equivalently
pure even zeta values of the form $\zeta_{2k}$, $k=1,2,3,\ldots$.
Thus $\rho^{\rm old}$ could still be adjusted freely by pure $\pi^2$ terms.

Furthermore, based on a study of the amplitudes in the vicinity of
the origin $u,v,w \to 0$, a simple all-orders formula for $\rho$
has been proposed~\cite{Basso:2020xts},
\bea
\rho = \det(\mathbb{I}+\mathbb{K})
  \,\exp\Bigl[ -\tfrac{1}{2} \zeta_2 \Gcusp \Bigr] \,,
\label{simplerho}
\eea
where $\mathbb{K}$ is the semi-infinite matrix
kernel of the BES equation~\cite{Beisert:2006ez},
which provides the cusp anomalous dimension to all orders
in terms of the $1,1$ matrix element of the matrix inverse,
\be
\frac{\Gcusp}{4}
= g^2 \, \biggl[ (\mathbb{I}+\mathbb{K})^{-1} \biggr]_{1,1} \,,
\label{BEScuspformula}
\ee
and $\mathbb{I}$ is the identity matrix.
The formula~(\ref{simplerho}) has the perturbative expansion,
\bea
\rho(g^2) &=& 1 - \zeta_4 \, g^4
+ \biggl[ \frac{50}{3} \zeta_6 + 8 (\zeta_3)^2 \biggr] \, g^6
- \biggl[ \frac{2891}{12} \zeta_8 + 160 \zeta_3 \zeta_5 \biggr] \, g^8
\nonumber\\
&&\null\hskip0.0cm
+ \biggl[ \frac{10265}{3} \zeta_{10} - 40 \zeta_4 (\zeta_3)^2
       + 1680 \zeta_3 \zeta_7 + 912 (\zeta_5)^2 \biggr]
\, g^{10}
\nonumber\\
&&\null\hskip0.0cm
- \biggl[ \frac{4857061891}{99504} \zeta_{12}
   - \frac{1600}{3} \zeta_6 (\zeta_3)^2
   - 608 \zeta_4 \zeta_3 \zeta_5
   + 18816 \zeta_3 \zeta_9 + 20832 \zeta_5 \zeta_7 \biggr] \, g^{12}
\nonumber\\
&&\null\hskip0.0cm
+ \biggl[ \frac{50570065}{72} \zeta_{14}
   - 6370 \zeta_8 (\zeta_3)^2  - \frac{24320}{3} \zeta_6 \zeta_3 \zeta_5 
   - 5040 \zeta_4 \zeta_3 \zeta_7 - 2736 \zeta_4 (\zeta_5)^2
\nonumber\\
&&\null\hskip0.5cm
   + 221760 \zeta_3 \zeta_{11} + 247296 \zeta_5 \zeta_9 + 126240 (\zeta_7)^2
 \biggr] \, g^{14}
\ +\ {\cal O}(g^{16}).
\label{rho}
\eea
Remarkably, it agrees with $\rho^{\rm old}$ to all seven loops to
which $\rho^{\rm old}$ was computed, up to the pure $\pi^2$ terms
which could not be fixed using the coaction principle.
In this paper, we adopt the value of $\rho$ given in \eqn{simplerho}
(see also ref.~\cite{Dixon:2023kop}, where this was done as well
for the eight-loop MHV amplitude).
Plugging this value for $\rho$ into \eqn{EZMHVtoR},
the remainder function $\RR$ is related to $\EE$ by
\be
\EE =
\frac{\exp\biggl[ \frac{\Gcusp}{4} (\EE^{(1)} + 2\zeta_2) + \RR \biggr]}
     {\det(\mathbb{I}+\mathbb{K})} \,.
\label{EZMHVtoR6simplerho}
\ee
Adoption of this $\rho$
completely fixes the ``proper'' normalization of the six-point
amplitude to all orders in perturbation theory.

The ratio of the old value of $\rho$ in \eqn{oldrho} to the
new value~(\ref{rho}) is
\bea
\frac{\rho^{\rm old}}{\rho} &=& 1
+ \zeta_4 \, g^4 - \frac{50}{3} \, \zeta_6 \, g^6
+ \frac{2905}{12} \, \zeta_8 \, g^8 - \frac{10375}{3} \, \zeta_{10} \, g^{10}
\nonumber\\
&&\null\hskip0.0cm
+ \frac{4937878055}{99504} \, \zeta_{12} \, g^{12}
- \frac{51698725}{72} \, \zeta_{14} \, g^{14} \ +\ {\cal O}(g^{16})\,.
\label{XtoZfactor}
\eea
All the results for the amplitudes in ref.~\cite{Caron-Huot:2019vjl}
--- which we now refer to as $\EE^{\rm old}$ for MHV
and $E^{\rm old}$, $\Et^{\rm old}$ for the NMHV components
(see \eqn{NMHVEform} below) ---
should be multiplied by $\rho^{\rm old}/\rho$ in order to convert to
the normalization used here:
\be
 \EE = \frac{\rho^{\rm old}}{\rho} \EE^{\rm old} \,, \quad
 E = \frac{\rho^{\rm old}}{\rho} E^{\rm old} \,, \quad
 \Et = \frac{\rho^{\rm old}}{\rho} \Et^{\rm old} \,.
\label{normshift}
\ee
When these equations are expanded out perturbatively, the new functions
can be obtained from the old ones by adding $\zeta_{4}$ times the
old functions at two lower loops, appropriate multiples of $\zeta_{6}$
times the old functions at three lower loops, and so on.

It is important to note that there is no one-loop ($\zeta_2$) term
in $\rho^{\rm old}/\rho$.  The coaction-satisfying basis of hexagon
functions $\Hhex$ contains independent constant elements
$\zeta_4$, $\zeta_6$, $\zeta_8$, etc., making it possible to
perform these perturbative shifts.  However, $\zeta_2$ is not
an independent constant, and so it would have been impossible to shift
the normalization by something proportional to $\zeta_2$.
Fortunately that is not required by \eqn{XtoZfactor}.

An interesting feature appears when we take the linear span of
all the iterated derivatives,
more specifically the iterated first coproducts
(see ref.~\cite{Caron-Huot:2019bsq}), of the
amplitudes in the new normalization.  Table~\ref{tab:oldMHVdim}
is copied from Table 8 of ref.~\cite{Caron-Huot:2019bsq}.
It shows the number of linearly independent $\{n,1,1,\ldots,1\}$
coproducts at weight $n$ for a given loop order $L$ of the MHV
amplitude $\EE^{\rm old}$ in the old normalization.
A green number in the table means that the number is saturated, meaning
that it is the same as at the next loop order, or in the case of seven
loops, it is the same as for the bigger NMHV case.
The minimal hexagon function space $\Hhex$ is defined to contain
all of the amplitude coproducts to all loop orders, and nothing more.
Hence a saturated number indicates the dimension of the true space $\HH$
at a given weight.
Table~\ref{tab:MHVdim} is the same as Table~\ref{tab:oldMHVdim},
except that the new normalization $\EE$ has been used.
Notice that the two tables are identical through weight 5,
but beginning at weight 6, and at loop orders 5 and above,
there are occasionally fewer independent coproducts in the new normalization.

\renewcommand{\arraystretch}{1.25}
\begin{table}[!t]
\centering
\begin{tabular}[t]{l c c c c c c c c c c c c c c c}
\hline\hline
weight $n$
& 0 & 1 & 2 & 3 & 4 &  5 &  6 &  7 &  8 &  9 & 10 & 11 & 12 & 13 & 14
\\\hline\hline
$L=1$
& \green{1} & \green{3} & \blue{1} &  &  &  &  &  &  &  &  &  &   &  & 
\\\hline
$L=2$
& \green{1} & \green{3} & \green{6} & 4 &
 \blue{1} &  &  &  &  &  &  &  &   &  & 
\\\hline
$L=3$
& \green{1} & \green{3} & \green{6} & \green{13} & 14 &
  \blue{6} & \blue{1} &  &  &  &  &  & 
&  & \\\hline
$L=4$
& \green{1} & \green{3} & \green{6} & \green{13} & \green{27} & 35
& 20 & \blue{6} & \blue{1} &  &  &  &  &  & 
\\\hline
$L=5$
& \green{1} & \green{3} & \green{6} & \green{13} & \green{27} & \green{54}
& 78 & 51 & \blue{21} & \blue{6} & \blue{1} &  &  &  & 
\\\hline
$L=6$
& \green{1} & \green{3} & \green{6} & \green{13} & \green{27} & \green{54}
& \green{105} & 170 & 128 & 58 &
\blue{21} & \blue{6} & \blue{1} &  & 
\\\hline
$L=7$
& \green{1} & \green{3} & \green{6} & \green{13} & \green{27} & \green{54}
& \green{105} & \green{200} & 338 & 300 & 159 & \blue{62} &
\blue{21} & \blue{6} & \blue{1}
\\\hline\hline
\end{tabular}
\caption{The number of independent $\{n,1,1,\ldots,1\}$ coproducts
of the MHV amplitudes in the {\it old} normalization, $\EE^{{\rm old}\,(L)}$, through $L=7$ loops.
A green color indicates saturation of the hexagon function space.
A blue number denotes saturation of the space of
$k^{\rm th}$-final entries, where $k=2L-n$,
as indicated by the $(L,n)$ number being the same as the
$(L+1,n+2)$ number.
The seven loop entry \blue{62} is discussed in the text.}
\label{tab:oldMHVdim}
\end{table}

\renewcommand{\arraystretch}{1.25}
\begin{table}[!t]
\centering
\begin{tabular}[t]{l c c c c c c c c c c c c c c c}
\hline\hline
weight $n$
& 0 & 1 & 2 & 3 & 4 &  5 &  6 &  7 &  8 &  9 & 10 & 11 & 12 & 13 & 14
\\\hline\hline
$L=1$
& \green{1} & \green{3} & \blue{1} &  &  &  &  &  &  &  &  &  &  &  & 
\\\hline
$L=2$
& \green{1} & \green{3} & \green{6} & 4 & \blue{1}
  &  &  &  &  &  &  &  &  &  & 
\\\hline
$L=3$
& \green{1} & \green{3} & \green{6} & \green{13} & 14 & \blue{6} & \blue{1}
  &  &  &  &  &  &  &  & 
\\\hline
$L=4$
& \green{1} & \green{3} & \green{6} & \green{13} & \green{27} & 35
& 20 & \blue{6} & \blue{1} &  &  &  &  &  & 
\\\hline
$L=5$
& \green{1} & \green{3} & \green{6} & \green{13} & \green{27} & \green{54}
& 77 & 51 & \blue{21} & \blue{6} & \blue{1} &  &  &  & 
\\\hline
$L=6$
& \green{1} & \green{3} & \green{6} & \green{13} & \green{27} & \green{54}
& \green{102} & 163 & 126 & 58 & \blue{21} & \blue{6} & \blue{1} &  & 
\\\hline
$L=7$
& \green{1} & \green{3} & \green{6} & \green{13} & \green{27} & \green{54}
& \green{102} & \green{190} & 318 & 293 & 159 & \blue{62} & \blue{21} &
\blue{6} & \blue{1}
\\\hline\hline
\end{tabular}
\caption{Same as Table~\ref{tab:oldMHVdim}, but for the
\emph{new} amplitude normalization $\EE$, which results in fewer
independent coproducts for $L>4$ and $n$ from 6 to 9,
as discussed in the text.}
\label{tab:MHVdim}
\end{table}

In particular, the saturated number at weight 6 is smaller by three
functions in the new normalization, 102 versus the old 105.
Inspecting the function space more closely, we find that three parity-even
functions, which are $\zeta_4$ multiplied by certain weight two functions,
are \emph{locked} to the other parity-even weight 6 functions.
That is, these functions are no longer required to have independent
coefficients, provided that they are added to the other functions at
that weight with specific coefficients.
As we will discuss further in section~\ref{sec:copparitylocking},
a similar locking of $\zeta_4$ times lower-weight functions
(and in one case, $\zeta_6$ times a lower-weight function)
can be established at weight 7, and in the parity-odd subsector,
through weight 9.  This locking is analogous to what happens
with the pure constants $\zeta_2$ and the odd zeta values,
which also are not independent elements of $\HH$, but the constants
still have to be specified at the point $(u,v,w)=(1,1,1)$ and they
can be forced to be nonzero~\cite{Caron-Huot:2019bsq}.  But in this case
what is being locked is not a constant but a whole beyond-the-symbol function.
A glimpse of such behavior was also seen for heptagon
functions~\cite{Dixon:2020cnr} in the parity-odd sector at weight 6,
where functions that were $\zeta_3$ times lower-weight odd functions
were locked.  However, in that case the evidence of locking
--- that is, the saturation of weight 6 odd at a lower number of functions
--- was based only on four loop results,
and was not as compelling as it is here.

In Tables~\ref{tab:oldMHVdim} and \ref{tab:MHVdim}, we also highlight in
blue a second kind of saturation, or stabilization.  This stabilization
has to do with the number of independent $k^{\rm th}$ final entries,
or $k$ derivatives of the $L$-loop amplitude $\EE^{(L)}$, for fixed $k$,
which appears at weight $(2L-k)$.  It can be seen by comparing the
number at $(L,n)$ with the number at $(L+1,n+2)$.  If the two numbers
are the same, the number of independent $k^{\rm th}$ final entries has
stabilized, and one can obtain relations between the $k^{\rm th}$ final
entries by examining the linear relations between the larger set of
all possible final entries, and the independent ones.  Such
{\it multi-final-entry relations}
can be very helpful in bootstrapping to higher loops, where one might
not have a complete construction of the function space at weight $2L$,
but just to some smaller weight $2L-k$, because it reduces the number
of functions and unknown parameters in an ansatz.  Such an
approach was applied in the hexagon and heptagon bootstraps for
$k=1,2$~\cite{Caron-Huot:2019vjl,Drummond:2018caf}.
More dramatically, it was applied empirically, up to $k=3$, to bootstrap the three-point
form factor of the operator ${\rm tr}\phi^2$ through five loops~\cite{Dixon:2020bbt}, and up to $k=7$
through eight loops~\cite{Dixon:2022rse}.  It was also applied empirically to bootstrap the three-point form factor of ${\rm tr}\phi^3$ through six loops~\cite{Basso:2024hlx} using multi-final relations up to $k=4$, and through eight loops~\cite{Dixon:2026ogj,DixonLiToAppear} using up to $k=7$.
In the present context of the six-point amplitudes, the multi-final entry relations are the same for both old and new values of
$\rho$.  We will discuss these relations further
in section~\ref{sec:multiplefinalentry},
where we will argue that the seven-loop triple-final-entry number
\blue{62} has stabilized as well.

\section{NMHV review}
\label{sec:NMHVreview}

In this section we review the general structure of the six-point 
NMHV amplitude in planar $\cN=4$ SYM.  We will be quite brief and refer to
refs.~\cite{Caron-Huot:2019vjl,Caron-Huot:2019bsq} for further details,
adopting the same notation used there.

We define momentum
super-twistors~\cite{Hodges:2009hk,Mason:2009qx} by
\be
\mathcal{Z}_i = (Z_i \, | \, \chi_i), \qquad 
Z_i^{R=\alpha,\dot\alpha} = 
(\lambda_i^\alpha , x_i^{\beta \dot\alpha}\lambda_{i\beta}),
\qquad
\chi_i^A= \theta_i^{\alpha A}\lambda_{i \alpha} \,.
\ee
Dual superconformal invariants known as $R$-invariants~\cite{Drummond:2008vq}
can be constructed from five-brackets of the $\mathcal{Z}_a$,
\be
(f)\ \equiv\ [abcde]\ =\ 
\frac{\delta^4\bigl(\chi_a \langle bcde\rangle + {\rm cyclic}\bigr)}
{\langle abcd\rangle\langle bcde\rangle
\langle cdea\rangle\langle deab\rangle\langle eabc\rangle}\,.
\label{five_bracket_def}
\ee
In the six-point case we can label the five-bracket $[abcde]$
by the missing $6^{\rm th}$ leg $(f)$.

Then the six-point NMHV amplitude can be expressed in terms of permutations
of a parity-even function $E$ and a parity-odd function $\Et$:
\begin{align}
&\frac{{\cal A}_6^{\rm NMHV}}{{\cal A}_6^{\rm BDS\text{-}like}}\ =\ \frac{1}{2}\Bigl[
 [(1) + (4)] E(u,v,w) + [(2) + (5)] E(v,w,u) + [(3) + (6)] E(w,u,v) 
\nonumber \\
&\hskip2.2cm 
+ [(1) - (4)] \Et(u,v,w) - [(2)-(5)] \Et(v,w,u)
  + [(3) - (6)] \Et(w,u,v) \Bigr] \,. \ \ \ 
\label{NMHVEform}
\end{align}
The normalizing amplitude ${\cal A}_6^{\rm BDS\text{-}like}$ in \eqn{NMHVEform}
is the same as in the MHV case~(\ref{BDSlikefromBDS}), and in particular
it also includes the new normalization factor $\rho$.

At $L$ loops in the perturbative expansion in $g^2$, the
BDS-like normalized amplitudes are assumed to belong to
the weight-$2L$ part of $\Hhex$:
\be
\EE^{(L)}, \, E^{(L)}, \, \Et^{(L)} \ \in\ \Hhex_{2L} \,.
\label{Eareweight2L}
\ee
The ratio function ${\cal P}$ is defined by dividing the NMHV amplitude
by the MHV amplitude,
\begin{align}
&\frac{{\cal A}_6^{\rm NMHV}}{{\cal A}_6^{\rm MHV}}\ =\ \frac{1}{2}\Bigl[
 [(1) + (4)] V(u,v,w) + [(2) + (5)] V(v,w,u) + [(3) + (6)] V(w,u,v) 
\nonumber \\
&\hskip2.2cm 
+ [(1) - (4)] \tilde{V}(u,v,w) - [(2)-(5)] \tilde{V}(v,w,u)
  + [(3) - (6)] \tilde{V}(w,u,v) \Bigr] \,. \ \ \ 
\label{NMHVPform}
\end{align}
Its components are given simply by
\be
V = \frac{E}{\EE} \,, \qquad \Vt = \frac{\Et}{\EE} \,,
\label{VfromE}
\ee
and $\rho$ cancels out of $V$ and $\Vt$.
At $L$ loops, the remainder function $\RR$, and ratio function
components $V$, and $\tilde{V}$ are all pure functions of
uniform transcendental weight $2L$, but they do not belong
to $\Hhex$.  Whenever one needs their behavior in a certain region,
it is usually simplest to compute the values of $\EE$, $E$ and $\Et$
first, and then extract the values for $\RR$, $V$ and $\Vt$ from the
perturbative expansions of eqs.~(\ref{EZMHVtoR})
and (\ref{VfromE}).


\section{Bootstrapping the six-particle NMHV amplitude}
\label{sec:constraints}

\subsection{Dihedral and final-entry conditions}
\label{subsec:dihfe}

The general linear combination of all functions with transcendental
weight $2L$ forms an initial ansatz for each of the (cosmically normalized)
functions $\EE^{(L)}$, $E^{(L)}$, and $\Et^{(L)}$. These functions inherit
a set of discrete symmetries, eqs.~(\ref{cycledef}) and (\ref{flipdef}),
from the dihedral symmetry of the full superamplitude:
$\EE$ is fully symmetric under all permutations of $u,v,w$, while
under the $u\lr w$ flip we have
\be
E(u,v,w)=E(w,v,u)\,,\quad \Et(y_u,y_v,y_w)=-\Et(y_w,y_v,y_u) \, .
\ee
We impose the ``gauge'' condition~\cite{Dixon:2014iba}
\be
\Et(y_u,y_v,y_w)+\Et(y_v,y_w,y_u)+\Et(y_w,y_u,y_v)=0\,,
\ee
to remove an unphysical degree of freedom in the function $\Et$,
arising because the $R$ invariants obey
\be
(1)+(3)+(5)\ =\ (2)+(4)+(6).
\ee

We also wish to impose a ``final entry condition'' on the NMHV
amplitude~\cite{CaronHuotPrivate,Dixon:2015iva,Caron-Huot:2019vjl}
that follows from the $\bar{Q}$
equation~\cite{CaronHuot:2011ky,Bullimore:2011kg,CaronHuot:2011kk}.
The allowed combinations of $R$ invariants and final symbol entries are
\bea
&&(1) \, d\ln b \,,\nonumber\\
&&(1) \, d \ln\biggl(\frac{m_w}{y_v m_u}\biggr) \,,
\label{dlnfinalentries}\\
&&\Bigl[ (2) + (3) + (5) + (6) \Bigr] d \ln m_v
+ (1) \, d\ln(m_w y_u)
+ (4) \, d \ln(m_u y_w) \,,
\nonumber
\eea
along with their cyclic images.  These constraints link $E$ and $\Et$,
so their ans\"{a}tze are not independent.

As discussed further in
section~\ref{subsec:NMHVtriplefinalentry}, because we only have
a workable basis for $\Hhex$ through weight 11, we construct the ansatz for
the seven-loop NMHV amplitude at the level of its $\{11,1,1,1\}$
triple coproducts.  After applying the NMHV final entry
conditions~(\ref{dlnfinalentries}), in conjunction with the
40 adjacent pairs of symbol entries observed for
$\Hhex$~\cite{Caron-Huot:2018dsv,Caron-Huot:2019bsq},
together with dihedral symmetries, we need to construct ans\"{a}tze
for 43 parity-even and 43 parity-odd weight 11 functions.
There are 1718 (418) functions in our weight 11 even (odd) basis,
at full function level.  Thus the total initial number of unknowns is 
\be
43 \times (1718 + 418) = 91,\!848.
\label{NMHV7initialparameters}
\ee
This number is about 8 times larger than the number of
initial unknowns for the seven-loop MHV
amplitude~\cite{Caron-Huot:2019vjl}.
It is also somewhat larger than the number of parameters solved for in any
single stage of the eight-loop MHV amplitude construction,
where the bootstrap was assisted by using antipodal
duality~\cite{Dixon:2023kop}.  On the other hand, it is not a particularly large number of unknowns for modern linear algebra methods.

\subsection{Strict collinear limit}
\label{subsec:coll}

There are still some residual dihedral symmetry relations
that can be imposed on the ansatz, but the bulk of the constraints
come from the collinear and multi-Regge limits.
The ratio function must vanish in the strict (leading power)
collinear limit,
which at the component level implies the condition,
\be
V^{(L)}(w,u,v) + V^{(L)}(v,w,u) \to 0, \quad L>0, \qquad \hbox{as } v \to 0, \quad u + w \to 1.
\label{Vcollvanish}
\ee
The limit can be taken in the Euclidean region.
We rephrase this homogeneous condition on $V$ as
an inhomogeneous condition on $E^{(7)}(w,u,v)+E^{(7)}(v,w,u)$,
using the fact that we know all of the lower-loop $E$ and $\EE$ functions,
as well as the seven-loop MHV function $\EE^{(7)}$.
Then we take triple coproducts of the condition, so that we can express it
in terms of our $\{11,1,1,1\}$ ansatz.  The relevant coproduct ``directions''
in the collinear limit are $F^v$ (which computes the leading $v$ behavior
of the $v$ derivative as $v\to 0$), $F^u+F^{1-w}$ and $F^{1-u} + F^w$
(which together compute the derivative along the $u+w=1$ line).
These direction coproduct operations get combined with each other three times
to generate combinations of the $\{11,1,1,1\}$ triple coproducts. 
Hence we constrain combinations like
\be
E^{v,v,v}, \quad E^{v,v,u} + E^{v,v,1-w}, \quad
E^{v,w,u} + E^{v,w,1-w} + E^{v,1-u,u} + E^{v,1-u,1-w}, 
\label{colltriplecop}
\ee
and so on, as $v\to0$ and $u + w \to 1$.

\subsection{Multi-Regge limit}
\label{subsec:MRK}

We also impose the proper factorized behavior in the multi-Regge limit (MRK).
This limit can be taken in either $2\to4$ or $3\to3$ scattering kinematics,
as the results are closely related to each other.  In the $2\to4$ case,
the cross ratio $u$ is analytically continued out of the Euclidean
region, $u \to u e^{-2\pi i}$, and then $u$ is sent to 1 while $v,w\to0$,
holding fixed
\be
\frac{v}{1-u} \equiv \frac{1}{|1-z|^2} \,, \qquad
\frac{w}{1-u} \equiv \frac{|z|^2}{|1-z|^2} \,.
\label{zzbardef}
\ee
In this limit the parity-odd variables become
\be
y_u = 1,\qquad
y_v = \frac{1-\bar{z}}{1-z} \,, \qquad
y_w = \frac{(1-z)\bar{z}}{(1-\bar{z})z} \,.
\label{yMRK}
\ee
The 6-point MRK limit of NMHV amplitudes has been described in
refs.~\cite{Lipatov:2012gk,Basso:2014pla,Dixon:2014iba,Caron-Huot:2019vjl}.
At each order in perturbation theory, large logarithms are developed
in $(1-u)$, or alternatively in $\tau = \sqrt{vw} = (1-u)|z|/|1-z|^2$. 
The coefficients of each power of $\ln\tau$ are single-valued
(real analytic) functions of $z \in \mathbb{C}$, in fact they are
single-valued HPLs (SVHPLs)~\cite{BrownSV,Dixon:2012yy}
${\cal L}_{\vec{a}}(z,\bar{z})$, $a_i \in \{0,1\}$.

In particular, in the ancillary file {\tt hexMRKL1-7.m}~\cite{CosmicWebsite_NEW}
to ref.~\cite{Caron-Huot:2019vjl} the limiting behavior of the MHV
amplitudes and NMHV amplitudes were provided in terms of
a certain Fourier-Mellin integral,
\bea
{\rm FM}[\ln\tau+i\pi] &=& 2 g^2 \sum_{n=-\infty}^\infty
(-1)^n\left(\frac{-z}{-\bar{z}}\right)^{\frac{n}{2}}
\cP\int_{-\infty}^{+\infty}
d\nu\frac{\Phi_{\textrm{Reg}}(\nu,n)}{(\nu^2+\frac{n^2}{4})}
\, |z|^{2i\nu}e^{-(\ln \tau+i \pi)\omega(\nu,n)} \,, \label{MHVFM}\\
\widetilde{{\rm FM}}[\ln\tau+i\pi] &=& 2 g^2 \sum_{n=-\infty}^\infty
(-1)^n\left(\frac{-z}{-\bar{z}}\right)^{\frac{n}{2}}
\cP\int_{-\infty}^{+\infty}
d\nu\frac{\Phi_{\textrm{Reg}}(\nu,n)}{(\nu^2+\frac{n^2}{4})}
\bar{H}(\nu,n) \, |z|^{2i\nu}e^{-(\ln \tau+i \pi)\omega(\nu,n)} \,,
\nonumber\\
&{~}&  \label{NMHVFM}
\eea
where $\cP$ is a principal part prescription,
\bea
\omega_{ab} &=& \frac{\Gamma_{\rm cusp}}{4}\,\ln|z|^2\,,\\
\delta &=& \frac{\Gamma_{\rm cusp}}{4} \, \ln\frac{|z|^2}{|1-z|^4}\,,\\
\tau &=& \sqrt{vw}=\frac{(1-u)|z|}{|1-z|^2} \,,
\eea
$\omega(\nu,n)$ is the BFKL eigenvalue, $\Phi_{\textrm{Reg}}(\nu,n)$ the
regularized MHV impact factor, and $\bar{H}$ the factor needed to convert
it to NMHV.   
In refs.~\cite{DelDuca:2022skz,Dixon:2023kop}, a slightly different normalization was used, which we will adopt here:
\bea 
  \Sigma(\ln\tau) &=& \frac{1}{2\pi} {\rm FM}[\ln\tau] 
  = \sum_{L=1}^\infty g^{2L} \sum_{n=0}^{L-1} \Sigma^{(L)}_n (\ln\tau)^n \,, \\
  \tilde{\Sigma}(\ln\tau) &=& \sum_{L=1}^\infty g^{2L} \sum_{n=0}^{L-1} \tilde{\Sigma}^{(L)}_n (\ln\tau)^n \,, \\
  \frac{1}{2\pi} \widetilde{{\rm FM}}[\ln\tau] 
  &=& \frac{\tilde{\Sigma}(z,\bar{z};\ln\tau) - \bar{z} \, \tilde{\Sigma}(1/z,1/\bar{z};\ln\tau)}{1-\bar{z}} \,. 
\label{FMtilde_Sigmat}
\eea

The $2\to4$ multi-Regge limiting behavior of the MHV amplitude $\EE$
is given in terms of $\Sigma(\ln\tau+i\pi)$ by
\bea
\EE(u,v,w)\Big|_{\rm MRK} &=& \frac{1}{\rho}
\exp\biggl[ - \frac{\Gcusp}{4} \biggl(
  (\ln\tau+i\pi)^2 + \frac{1}{4} (\cL_0)^2 - 4 \zeta_2 \biggr) \biggr]
\nonumber\\&&\hskip0.2cm\null
\times
\biggl\{ \cos\biggl(\pi\frac{\Gcusp}{4} \cL_0 \biggr)
     + i\pi \Sigma(\ln\tau+i\pi) \biggr\} \,,
\label{MHVfromSigma}
\eea
where $\cL_0 = \ln|z|^2$.  The corresponding NMHV relation is 
\bea
\Bigl[ E(u,v,w) + E(w,u,v) &+& \Et(u,v,w) - \Et(w,u,v) \Bigr] \Big|_{{\rm MRK},\ \bar{z}\to0}
\nonumber\\
&=& \frac{1}{\rho}
\exp\biggl[ - \frac{\Gcusp}{4} \biggl(
  (\ln\tau+i\pi)^2 + \frac{1}{4} (\cL_0)^2 - 4 \zeta_2 \biggr) \biggr]
\nonumber\\&&\hskip0.2cm\null
\times
\biggl\{ \cos\biggl(\pi\frac{\Gcusp}{4} \cL_0 \biggr)
     + i\pi \tilde{\Sigma}(\ln\tau+i\pi) \biggr\} \,.
\label{NMHVfromSigmat}
\eea
The NMHV matching should be done as $\bar{z} \to 0$ in order to project onto the pure transcendental functions on the left-hand side of the equation; otherwise there are contributions from the explicit $\bar{z}$ factors in \eqn{FMtilde_Sigmat}.

Again at seven loops we must take triple coproducts of \eqn{NMHVfromSigmat}
in order to use the MRK limits of our basis functions through weight 11.
From \eqns{zzbardef}{yMRK} we see that the coproducts on the MRK surface
(holding $(1-u)$ fixed) are related to those in the bulk by
\be
F^z = F^w - F^{y_w} \,, \qquad
F^{1-z} = - F^v - F^w - F^{y_v} + F^{y_w} \,.
\label{zcop}
\ee
When the right-hand side of \eqn{NMHVfromSigmat} is expressed in terms of
SVHPLs, it is straightforward to take the $z$ and $1-z$ coproducts,
using
\bea
[ \cL_{0,\vec{a}} ]^z &=& \cL_{\vec{a}} \,, \label{cLcop1}\\
\left[ \cL_{1,\vec{a}} \right]^{1-z} &=& - \cL_{\vec{a}} \,, \label{cLcop2}\\
\left[ \cL_{1,\vec{a}} \right]^z &=&
\left[ \cL_{0,\vec{a}} \right]^{1-z} = 0\,.
\label{cLcop3}
\eea
Because of the single-valuedness, it is
sufficient to match just the holomorphic coproducts, $F^{z,z,z}$, $F^{z,z,1-z}$,
and so on.

As at lower loops for the NMHV configuration~\cite{Caron-Huot:2019vjl},
it was not necessary to use all of the MRK information to fix the
seven-loop NMHV amplitude.  We used the coefficients of $\ln^k\tau$
for $k=2,3,\ldots,10$ to determine the amplitude, leaving the $\ln^1\tau$
and $\ln^0\tau$ coefficients as a check.  In the ancillary file
{\tt MRKSigmaSigmat.txt}~\cite{CosmicWebsite_NEW} we provide the
seven-loop coefficients of $\tilde\Sigma$,
as well as all the lower-loop MHV ($\Sigma$) and NMHV ($\tilde\Sigma$) coefficients.
(We use the coupling $g^2$ in this file, while $a=2g^2$ was
used in {\tt hexMRKL1-7.m}.  We also use a slightly different
SVHPL representation.)

Given the reasonably large number of unknowns~(\ref{NMHV7initialparameters})
and linear equations (a few hundred thousand), it was necessary to first
solve them over the prime field $\mathbb{Z}_p$ for two different primes,
$p=2147483659$ and $p=2147483693$.  Because most of the rational-number
coefficients of the basis functions in the solution were integers,
it was not difficult to reconstruct the $\mathbb{Q}$-valued solution from
the two $\mathbb{Z}_p$ solutions.  The equations could then be checked
over $\mathbb{Q}$.

\subsection{Near-collinear operator product expansion check}
\label{subsec:ope}

With the seven-loop NMHV amplitude completely fixed by the leading-order
collinear vanishing and by the multi-Regge limits, we can subject
it to various cross checks.  Besides the $\ln^1\tau$
and $\ln^0\tau$ terms in the multi-Regge limit,
another powerful check is provided by the amplitude's behavior
near the collinear limit in the Euclidean region.  This behavior is governed,
to any order in the coupling, by the Wilson loop (or Pentagon) Operator Product
Expansion~\cite{Alday:2010ku,Basso:2013vsa,Basso:2013aha,Basso:2014koa,%
Basso:2014jfa,Basso:2014nra,Belitsky:2014sla,Belitsky:2014lta,Basso:2014hfa,%
Belitsky:2015efa,Basso:2015rta,Basso:2015uxa,Belitsky:2016vyq}.
The limit is usually described by the variables
$T=e^{-\tau}$, $S=e^{\sigma}$, and $F=e^{i\phi}$, where $v=T^2/(1+T^2)$,
and it corresponds to $T\to0$, like the collinear limit discussed above,
but now keeping power-suppressed terms in $T$ (or $v$).
There is a straightforward recipe for computing the first couple of terms
in the $T$ expansion, which was described and carried out through six loops in
ref.~\cite{Caron-Huot:2019vjl}, so we will not repeat its description here.

In the ancillary file {\tt W1111L0-6.m}~\cite{CosmicWebsite_NEW}
for ref.~\cite{Caron-Huot:2019vjl}, the $T^{|m|} F^{m}$ contributions
to this expansion were provided for the $(1111)$ component of the
framed NMHV Wilson loop, for $m=-2,-1,1,2$, through six loops, which
formed the basis for the NMHV OPE checks in that paper, as well
as the $T^2 F^0$ coefficient, which was extracted from the amplitude alone.
For the seven loop NMHV amplitude, we have extracted the $m=-1,1$ terms,
i.e.~the $TF$ and $T/F$ coefficients,
and they agree perfectly with the OPE predictions.
In the ancillary file
{\tt R1111\_L7.txt}~\cite{CosmicWebsite_NEW}, we provide the seven-loop results for the $(1111)$ component
of the ratio function (not the framed Wilson loop).  The expressions
contain tens of thousands of terms, so the check is a rather stringent one.

\subsection{Factorization limit check}
\label{subsec:fact}

The NMHV amplitude has a pole at tree level when the three-particle
invariant $s_{i,i+1,i+2} = x_{i,i+3}^2$ vanishes.
The amplitude exhibits universal factorization behavior near such multi-particle poles.
In this limit, two of the cross ratios become large, say $u\sim{}w\to\infty$ for
$s_{345} = x_{36}^2 \to 0$.  The third cross ratio, $v$, can be taken to 1
in order to simplify the analysis, because the amplitude is very simple
on the entire line $(u,1,u)$; see \sect{subsec:lineuu1}.
This limit has been studied via the Pentagon OPE~\cite{BSVfact}.
In ref.~\cite{Dixon:2023kop}, the explicit OPE predictions are provided
through seven loops for NMHV (and eight loops for MHV using a result of
Caron-Huot~\cite{CaronHuotPrivate}).
This NMHV limit was checked previously
through four loops in ref.~\cite{Dixon:2015iva}.
We evaluated the seven-loop NMHV amplitude component $E^{(7)}(u,v,w)$
on the line $(u,v,w)=(u,1,u)$ (see also \sect{subsec:lineuu1}
for numerical plots). We then let $u = 1/z$ and took $z\to0$,
and we found perfect agreement with the expression
$D^{(8)}(z) = E^{(7)}(1/z,1,1/z)|_{z\to0}$ given in
ref.~\cite{Dixon:2023kop}, which relates the eight-loop MHV amplitude to the seven-loop NMHV amplitude.
The results at lower loop orders also agreed with the OPE predictions,
of course.

\section{Multiple final entry relations}
\label{sec:multiplefinalentry}

In this section we describe relations between the $k^{\rm th}$ final entries
of the MHV and NMHV amplitudes that are independent of the loop order $L$.
Such relations are very useful for bootstrapping in the coproduct formalism,
because they can greatly reduce the number of initial parameters in an
ansatz.  With the help of parity decompositions, we
will find that many of the relations have saturated or
stabilized by seven loops, and we can use this information to
find ``bonus'' final entry relations.  Furthermore we discuss
a cross-order relation between the amplitude
double final entries at loop order $L$,
and the (NMHV) amplitude at order $L-1$.

\subsection{MHV single final entries}
\label{subsec:MHVsinglefinalentry}

We remarked in section~\ref{sec:newcosmicnorm} that the number of linearly
independent $k^{\rm th}$ final entries generally stabilizes at a sufficiently
high number of loops, for small enough $k$.  For example, in
Table~\ref{tab:MHVdim} we see that there are 6 final entries
($k=1$, or weight $n=2L-1$) for the MHV amplitude, not 9.
This is not surprising, because the $\bar{Q}$
equation~\cite{Bullimore:2011kg,CaronHuot:2011kk} leads to the three
final-entry relations,
\be
\EE^{1-u_i} = - \EE^{u_i} \,.
\label{MHVfe}
\ee
(These relations were originally derived for the remainder function $\RR$,
but the one-loop amplitude $\EE^{(1)}$ also obeys them,
so by \eqn{EZMHVtoR} $\EE$ must obey them to all loop orders.)

\subsection{MHV double final entries}
\label{subsec:MHVdoublefinalentry}

Table~\ref{tab:MHVdim} also indicates that there are 21 MHV double final
entries ($k=2$, or weight $n=2L-2$).  Inspecting them more closely,
12 are parity-even and 9 are parity-odd.
How many MHV double final entries should we expect?
In refs.~\cite{Caron-Huot:2018dsv,Caron-Huot:2019bsq} it
was remarked that for the hexagon function space as a whole,
imposing the branch-cut conditions and the extended Steinmann relations
iteratively leads to 40 independent pairs of adjacent symbol entries;
that is, there are 41 adjacency relations among the $9\times9 = 81$
possible pairs of 9 letters.
(Integrability alone provides only 26 relations.)
Now let us also impose the MHV final-entry conditions~(\ref{MHVfe}),
which are really $9\times3=27$ conditions, $\EE^{x,1-u_i} = -\EE^{x,u_i}$
for any of the 9 letters $x$.  The 40 adjacency relations
and the 27 MHV final-entry conditions together constitute 56 independent
relations (30 even and 26 odd), and they reduce the expected number of pairs to 25,
15 parity-even and 10 parity-odd.

The $\bar{Q}$ equations also can be used to constrain the
MHV double final entries~\cite{CaronHuotPrivate}.
There are six such relations, three even and three odd,
\bea
\EE^{y_v,y_u} &=& \EE^{y_w,y_u} - \EE^{y_v,y_w}  + \EE^{y_v,y_v} + \EE^{w,u} \,,
\label{MHVQbarEven1}\\
\EE^{y_w,y_v} &=& \EE^{y_u,y_v} - \EE^{y_w,y_u}  + \EE^{y_w,y_w} + \EE^{u,v} \,,
\label{MHVQbarEven2}\\
\EE^{y_u,y_w} &=& \EE^{y_v,y_w} - \EE^{y_u,y_v} + \EE^{y_u,y_u} + \EE^{v,w}  \,,
\label{MHVQbarEven3}\\
\EE^{1-u,y_u} &=& \EE^{y_v,v} - \EE^{y_w,u} - \EE^{v,y_w} \,,
\label{MHVQbarOdd1}\\
\EE^{1-v,y_v} &=& \EE^{y_w,w} - \EE^{y_u,v} - \EE^{w,y_u} \,,
\label{MHVQbarOdd2}\\
\EE^{1-w,y_w} &=& \EE^{y_u,u} - \EE^{y_v,w} - \EE^{u,y_v} \,.
\label{MHVQbarOdd3}
\eea
However, these relations are automatically satisfied by the 25 independent
pairs.

Since the number of independent functions in Table~\ref{tab:MHVdim}
has stabilized at 12 parity-even, and 9 parity-odd, there must be
three parity-even and one parity-odd ``bonus'' relations.
They are found to be,
\bea
\EE^{y_v,y_u} &=& \EE^{y_u,y_v} + \EE^{u,u} + \EE^{1-u,u} - \EE^{v,v} - \EE^{1-v,v} \,,
\label{MHVBonusEven1}\\
\EE^{y_w,y_v} &=& \EE^{y_v,y_w} + \EE^{v,v} + \EE^{1-v,v} - \EE^{w,w} - \EE^{1-w,w} \,,
\label{MHVBonusEven2}\\
\EE^{y_u,y_w} &=& \EE^{y_w,y_u} + \EE^{w,w} + \EE^{1-w,w} - \EE^{u,u} - \EE^{1-u,u} \,,
\label{MHVBonusEven3}\\
\EE^{1-u,y_u} &=&  - \EE^{y_u,u} - \EE^{v,y_w} + \EE^{y_w,v} \,.
\label{MHVBonusOdd}
\eea
The first three (even) equations permute into each other under cyclic
permutations, and flips do not give anything new.  The last (odd)
equation~(\ref{MHVBonusOdd}) appears to be asymmetric,
and dihedral permutations of it would naively seem to generate more equations,
but they turn out to all be equivalent to this relation when taking into
account the other 26 odd relations.  

Using all these relations, we can take the 12 independent parity-even
MHV double final entries to be
\be
\{ \EE^{u_i,u_i},\ \EE^{1-u_i,u_i},\ \EE^{y_i,y_i},\ \EE^{y_i,y_{i+1}} \},
\quad i = 1,2,3.
\label{MHVEvenDoubleIndep}
\ee
The remaining 33 even double final entries are given by
\bea 
\EE^{y_v,y_u} &=& \EE^{u,u} + \EE^{1-u,u} - \EE^{v,v} - \EE^{1-v,v} + \EE^{y_u,y_v} \,,
\label{MHVEvenDoubleRelA}\\
\EE^{u,v} &=& \EE^{v,v} + \EE^{1-v,v} - \EE^{w,w} - \EE^{1-w,w}
                    - \EE^{y_w,y_w} - \EE^{y_u,y_v} + \EE^{y_v,y_w} + \EE^{y_w,y_u} \,,
\label{MHVEvenDoubleRelB}\\
\EE^{1-u,v} &=& \EE^{u,u} + \EE^{1-u,u} - \EE^{v,v} - \EE^{1-v,v}
                    + \EE^{y_w,y_w} + \EE^{y_u,y_v} - \EE^{y_v,y_w} - \EE^{y_w,y_u} \,,
\label{MHVEvenDoubleRelC}\\
\EE^{u_i,1-u_j} &=& - \EE^{u_i,u_j} \,,
\label{MHVEvenDoubleRelD}\\
\EE^{1-u_i,1-u_j} &=& - \EE^{1-u_i,u_j} \,,
\label{MHVEvenDoubleRelE}
\eea
plus the dihedral images of these relations.

Similarly, we can take the 9 independent parity-odd
MHV double final entries to be
\be
\{ \EE^{u_i,y_j} \},\quad i,j = 1,2,3.
\label{MHVOddDoubleIndep}
\ee
The remaining 27 odd double final entries follow from the relations,
\bea
\EE^{1-u,y_u} &=& \frac{1}{2} \Bigl[
\EE^{v,y_u} + \EE^{w,y_u} - \EE^{u,y_v} - \EE^{w,y_v}
                       - \EE^{u,y_w} - \EE^{v,y_w} \Bigr] \,,
\label{MHVOddDoubleRelA}\\
\EE^{1-u,y_v} &=& \EE^{u,y_u} + \EE^{v,y_u} + \EE^{w,y_u}
  - \EE^{u,y_v} - \EE^{u,y_w} - \EE^{v,y_w} - \EE^{w,y_w} \,,
\label{MHVOddDoubleRelB}\\
\EE^{y_u,u} &=& \EE^{u,y_u} \,,
\label{MHVOddDoubleRelC}\\
\EE^{y_v,u} &=& \frac{1}{2} \Bigl[
- \EE^{v,y_u} - \EE^{w,y_u} + \EE^{u,y_v} - \EE^{w,y_v}
+ \EE^{u,y_w} + \EE^{v,y_w} \Bigr]
+ \EE^{w,y_w} \,,
\label{MHVOddDoubleRelD}\\
\EE^{y_i,1-u_j} &=& - \EE^{y_i,u_j} \,,
\label{MHVOddDoubleRelE}
\eea
and their dihedral images.

\subsection{MHV triple final entries}
\label{subsec:MHVtriplefinalentry}

We can perform a similar analysis for the MHV triple final entries,
$\EE^{x,y,z}$, where $x,y,z$ are generic letters.
We require the last two slots ($y,z$) to be in the 21-dimensional space
of MHV double final entries, and the first two slots ($x,y$) to
be in the generic 40-dimensional space of adjacent pairs.
The first requirement gives $9 \times 60 = 540$ relations,
and the second one $41 \times 9 = 369$ relations.  Solving the equations,
we find that there are 65 independent triple final entries,
34 parity-even and 31 parity odd.
Now we take the 58 and 62 triple final entries at six and seven loops,
shown in Table~\ref{tab:MHVdim}, and determine their parity.
There are 31 even and 27 odd at six loops,
and 31 even and 31 odd at seven loops.
Thus the even number has saturated, while the odd number already agrees
with the analysis based on the double final entries and the general 40-pair
restriction.  Hence the number of MHV triple final entries shown
in Tables~\ref{tab:oldMHVdim} and \ref{tab:MHVdim} has stabilized at \blue{62}.

We also conclude that there must be three ``bonus'' triple final
entry relations in the even sector.  We compare the 34 parity-even
functions inferred from the above analysis of double final entries and adjacent pairs with the
actual 31 functions found at six and seven loops.
We find that the bonus relations can be written as,
\bea
\EE^{1-u,u,u} &=& \EE^{u,1-u,u}
+ 2 \, \EE^{y_u,u,y_u} + \EE^{y_u,u,y_v} + \EE^{y_u,u,y_w}
+ 5 \, ( \EE^{y_u,v,y_u} + \EE^{y_u,w,y_u} )
\nonumber\\ &&\hskip0.0cm\null
- 2 \, ( \EE^{y_v,u,y_v} + \EE^{y_w,u,y_w} - \EE^{y_v,v,y_w} - \EE^{y_w,w,y_v}
      + \EE^{y_v,w,y_v} +\EE^{y_w,v,y_w} )
\nonumber\\ &&\hskip0.0cm\null
- 4 \, ( \EE^{y_v,v,y_u} + \EE^{y_w,w,y_u} )
+ \EE^{y_u,v,y_v} + \EE^{y_u,w,y_w}
- \EE^{y_v,v,y_v} - \EE^{y_w,w,y_w}
\nonumber\\ &&\hskip0.0cm\null
- \EE^{y_w,v,y_v} - \EE^{y_v,w,y_w} \,,
\label{BonusTripleEquation1}
\eea
%
%
plus the two equations obtained by cyclic permutations of this one.
There is some arbitrariness in how the bonus relations are written,
since they are modulo a large number of other relations.
We have checked that \eqn{BonusTripleEquation1} holds for
all loop orders through seven loops.

When the MHV seven loop amplitude was constructed~\cite{Caron-Huot:2019vjl},
a weight 12 basis was used to construct the ansatz,
but the manipulations were very slow, so most of the work was
done with the $\{11,1,1,1\}$ triple final entries.
At symbol level, there were 2553 even and 669 odd functions.
Using the double final entry conditions and cyclic symmetry,
$4\times 2553$ parameters were needed for
$\EE^{(7)\, w,w},\,\EE^{(7)\, 1-w,w},\,\EE^{(7)\, y_w,y_w},\,\EE^{(7)\, y_v,y_w}$,
and $2\times669$ parameters for $\EE^{(7)\, y_w,w},\,\EE^{(7)\, u,y_w}$,
for a total of 11,550 symbol-level parameters.
There are still further relations from dihedral symmetries; for example 
$\EE^{(7)\, w,w},\,\EE^{(7)\, 1-w,w},\,\EE^{(7)\, y_w,y_w},\,\EE^{(7)\, y_w,w}$,
are all even under the $(u\lr v)$ flip.
We also constrained the triple final entries to lie in the
65-dimensional space mentioned above.
Combining all these relations with the vanishing
of $\RR^{(7)}$ in the collinear limit, only 17 symbol-level parameters
remained~\cite{Caron-Huot:2019vjl}.  Applying the MRK limits, only one
parameter remained, at both symbol level and function level.
This parameter was fixed by requiring $\RR^{(7)}$ to be quadratic
in logarithms at the origin $(u,v,w)\to(0,0,0)$.  Then the OPE limits
were checked through all the $T^1$ terms as well as the $T^2 F^{\pm2}$
terms.

\subsection{NMHV single final entries}
\label{subsec:NMHVsinglefinalentry}

The NMHV single final-entry conditions are given in \eqn{dlnfinalentries}.
Including cyclic images, there are a total of $3 \times 6 = 18$ independent
functions.  (The five-brackets have parity-odd parts, so they have
order 6 under cyclic permutations.)

The 18 functions split into 9 parity-even and 9 parity-odd ones.
The naive number of final entries for the six NMHV amplitude components
--- three cyclic permutations of $E(u,v,w)$ and three of $\Et(u,v,w)$
--- would be $6 \times 9 = 54$, with 27 even and 27 odd.
Hence there are 18 even and 18 odd relations.  Some of these are
just the 9 first coproducts of the gauge condition
$\Et(u,v,w)+\Et(v,w,u)+\Et(w,u,v)=0$.  See ref.~\cite{Dixon:2015iva}
for the rest of the relations.
Table~\ref{tab:NMHVdim} gives the number of independent $\{n,1,\ldots,1\}$ coproducts of the 5 independent NMHV functions $E^{(L)}(u,v,w)$, $E^{(L)}(v,w,u)$, $E^{(L)}(w,u,v)$, $\tilde{E}^{(L)}(u,v,w)$ and $\tilde{E}^{(L)}(v,w,u)$, for loop orders $L = 1,2,\ldots,7$.
It shows that the 18 NMHV final entries stabilize by 
four loops.\footnote{This table also confirms the saturation of the \green{190}
weight 7 functions seen in the seven-loop MHV amplitude in 
Table~\ref{tab:MHVdim}. The \green{190} saturation is further confirmed
by the eight-loop MHV amplitude~\cite{Dixon:2023kop}.}

\renewcommand{\arraystretch}{1.25}
\begin{table}[!t]
\centering
\begin{tabular}[t]{l c c c c c c c c c c c c c c c}
\hline\hline
weight $n$
& 0 & 1 & 2 & 3 & 4 &  5 &  6 &  7 &  8 &  9 & 10 & 11 & 12 & 13 & 14
\\\hline\hline
$L=1$
& \green{1} & \green{3} & 3 &  &  &  &  &  &  &  &  &  &  &  & 
\\\hline
$L=2$
& \green{1} & \green{3} & \green{6} & 10 & \blue{5}
  &  &  &  &  &  &  &  &  &  & 
\\\hline
$L=3$
& \green{1} & \green{3} & \green{6} & \green{13} & 23 & 15 & \blue{5}
  &  &  &  &  &  &  &  & 
\\\hline
$L=4$
& \green{1} & \green{3} & \green{6} & \green{13} & \green{27} & 50
& 43 & \blue{18} & \blue{5} &  &  &  &  &  & 
\\\hline
$L=5$
& \green{1} & \green{3} & \green{6} & \green{13} & \green{27} & \green{54}
& 97 & 100 & 51 & \blue{18} & \blue{5} &  &  &  & 
\\\hline
$L=6$
& \green{1} & \green{3} & \green{6} & \green{13} & \green{27} & \green{54}
& \green{102} & 188 & 238 & 141 & 57 & \blue{18} & \blue{5} &  & 
\\\hline
$L=7$
& \green{1} & \green{3} & \green{6} & \green{13} & \green{27} & \green{54}
& \green{102} & \green{190} & 337 & 490 & 349 & 154 & \blue{58}
  & \blue{18} & \blue{5}
\\\hline\hline
\end{tabular}
\caption{Same as Table~\ref{tab:MHVdim}, but for the
NMHV amplitudes through $L=7$ loops.  The stabilization
of the double final entries at \blue{58} is discussed in the text.}
\label{tab:NMHVdim}
\end{table}

\subsection{NMHV double final entries}
\label{subsec:NMHVdoublefinalentry}

As in the MHV case, we convert the NMHV final-entry relations
to double final entry relations by taking their 9 coproducts,
for a total of $9\times 36$ relations.  We also require the adjacent
pairs to lie in the 40-dimensional space, for each of the six components,
for a total of $41\times 6$ relations.  Applying these $324+246=570$ linear
relations (not all independent) to the $6\times9\times9=486$ components
leaves 58 independent NMHV double final entries, of which 30 are parity-even
and 28 are parity-odd.  One choice of basis for them is
\bea
&&\{ U^{u,u}, U^{u,v}, U^{u,w}, U^{v,v}, U^{v,w},
U^{w,u}, U^{w,v}, U^{w,w}, U^{y_u,y_u}, U^{y_u,y_v}, 
V^{u,1-v}, V^{u,v}, V^{v,1-u},
\nonumber\\&&\hskip0.2cm
V^{w,u}, V^{w,v}, V^{y_u,y_w},
W^{u,v}, W^{u,w}, W^{v,1-w}, W^{w,1-v}, W^{w,v},
W^{y_u,y_u}, W^{y_u,y_w},
\Ut^{w,y_u}, \Ut^{y_u,v},
\nonumber\\&&\hskip0.2cm
\Vt^{u,y_v}, \Vt^{y_u,w},
\Wt^{w,y_w}, \Wt^{y_v,u}, \Wt^{y_w,u} \}, 
\label{NMHVdoubleevenindep}
\eea
for the 30 even ones, and
\bea
&&\{ U^{u,y_u}, U^{u,y_v}, U^{v,y_u}, U^{v,y_v}, U^{w,y_u}, U^{w,y_v},
V^{1-v,y_v}, V^{u,y_v}, V^{u,y_w}, V^{v,y_v}, V^{v,y_w},
W^{u,y_u}, W^{u,y_w},
\nonumber\\&&\hskip0.2cm
W^{v,y_u}, W^{v,y_w}, W^{w,y_u}, W^{w,y_w}, W^{y_u,w},
\Ut^{u,v}, \Ut^{w,1-v}, \Ut^{y_u,y_u},
\Vt^{u,w}, \Vt^{v,u}, \Vt^{w,u}, \Vt^{y_u,y_v},
\nonumber\\&&\hskip0.2cm
\Wt^{u,w}, \Wt^{v,u}, \Wt^{w,u} \},
\label{NMHVdoubleoddindep}
\eea
for the 28 odd ones, where
\bea
&&U\equiv E(u,v,w),\quad V\equiv E(v,w,u),\quad W\equiv E(w,u,v),
\nonumber\\
&&\Ut\equiv \Et(u,v,w),\quad \Vt\equiv \Et(v,w,u),\quad \Wt\equiv \Et(w,u,v).
\label{UVWdef}
\eea
(Do not confuse $V$ and $\Vt$ here with the components of the ratio function.)

Inspecting Table~\ref{tab:NMHVdim} for $L=6$
and $n=10$, there are 57 independent functions at six loops,
of which 30 are even and 27 are odd.
In fact the 30 even functions stabilized as far back as four loops.
To check the independence of the seven-loop weight 12
double coproducts using our weight 11 basis, we need to take one additional
coproduct, but we do find 30 even and 28 odd independent functions.
Hence the \blue{58} in Table~\ref{tab:NMHVdim} is stabilized,
and there are no bonus relations for the NMHV double final entries.

\subsection{NMHV triple final entries}
\label{subsec:NMHVtriplefinalentry}

Finally, we convert the NMHV double final entry relations to
triple final entry relations by prepending each of the 9 letters,
and we also require the first two of the 3 final entries to live in the
40 adjacent pair space.  These equations reduce the
$9\times9\times9\times6 = 4374$ NMHV triple final entries down
to just 166 linearly independent ones, of which 83 are even and 83 are odd.
We used these relations to construct the seven-loop NMHV ansatz.
The final seven-loop solution has only 154 independent triple final entries,
as tabulated in Table~\ref{tab:NMHVdim},
78 of which are parity-even and 76 are parity odd.
At six loops, 77 were parity even and 64 were parity odd.
Neither the even nor the odd numbers have stabilized yet, so we cannot make any firm conclusions
about the existence of any NMHV triple final entry bonus relations, based on seven loop information alone.

In constructing the seven-loop NMHV ansatz,
we start with the 83 even and 83 odd $\{11,1,1,1\}$ coproducts,
and then apply (many of) the dihedral symmetries that relate these
functions in a simple fashion.  We end up with 43 even
(and 43 odd) weight 11 functions that we need to write as arbitrary
linear combinations of the 1718 (418) even (odd) functions in our weight 11
basis.  Thus the initial number of unknowns, as discussed in
section~\ref{sec:constraints},
is $43 \times (1718 + 418) = 91,848$.
While this number is about 8 times larger than the number in the MHV case,
the various linear constraints, together with finite-field methods,
suffice to determine them all.

In the ancillary files \texttt{EZ7IndepTripleCoproducts.txt} and \texttt{NMHVTripleEquations.txt} accompanying this paper,
the seven-loop NMHV functions $E$ and $\tilde E$ are expressed in terms
of 166 $\{11,1,1,1\}$ triple coproducts, 83 parity-even and 83 parity-odd, written in the weight 11 YE/YO function basis
described in refs.~\cite{Caron-Huot:2019vjl,Caron-Huot:2019bsq}
(but in the new cosmic normalization). The linear equations needed to get all remaining triple coproducts are also provided. 
These are the core results of this paper.
In the ancillary file \texttt{EZMHVNMHV\_Y.txt} we provide all the lower-loop MHV and NMHV amplitudes (through six loops) in the new normalization.


\subsection{A cross-loop-order relation through seven loops}
\label{sec:crossorder}

In Table~\ref{tab:MHVNMHVdim} we give the number of independent
$\{n,1,1,\ldots,1\}$ coproducts for the combined system of
the MHV and NMHV amplitudes together, at a given loop order $L$.
The last line then combines all loop orders together.

\renewcommand{\arraystretch}{1.25}
\begin{table}[!t]
\centering
\begin{tabular}[t]{l c c c c c c c c c c c c c c c}
\hline\hline
weight $n$
& 0 & 1 & 2 & 3 & 4 &  5 &  6 &  7 &  8 &  9 & 10 & 11 & 12 & 13 & 14
\\\hline\hline
$L=1$
& \green{1} & \green{3} & 4 &  &  &  &  &  &  &  &  &  &  &  & 
\\\hline
$L=2$
& \green{1} & \green{3} & \green{6} & 10 & \blue{6}
  &  &  &  &  &  &  &  &  &  & 
\\\hline
$L=3$
& \green{1} & \green{3} & \green{6} & \green{13} & 23 & 15 & \blue{6}
  &  &  &  &  &  &  &  & 
\\\hline
$L=4$
& \green{1} & \green{3} & \green{6} & \green{13} & \green{27} & 50
& 50 & \blue{24} & \blue{6} &  &  &  &  &  & 
\\\hline
$L=5$
& \green{1} & \green{3} & \green{6} & \green{13} & \green{27} & \green{54}
& 97 & 117 & 70 & \blue{24} & \blue{6} &  &  &  & 
\\\hline
$L=6$
& \green{1} & \green{3} & \green{6} & \green{13} & \green{27} & \green{54}
& \green{102} & 188 & 255 & 179 & 78 & \blue{24} & \blue{6} &  & 
\\\hline
$L=7$
& \green{1} & \green{3} & \green{6} & \green{13} & \green{27} & \green{54}
& \green{102} & \green{190} & 337 & 490 & 409 & 209 & \blue{79} &
\blue{24} & \blue{6}
\\\hline
$L \leq 7$
& \green{1} & \green{3} & \green{6} & \green{13} & \green{27} & \green{54}
& \green{102} & \green{190} & 337 & 490 & 416 & 219 & \blue{82} &
\blue{24} & \blue{6}
\\\hline\hline
\end{tabular}
\caption{The number of independent $\{n,1,1,\ldots,1\}$ coproducts
of the MHV and NMHV amplitudes, combined together, through $L=7$ loops.
The notation is the same as in the previous tables.
This table extends Table~4 of ref.~\cite{Caron-Huot:2019bsq}, but
with fewer independent coproducts due to the new normalization factor $\rho$.
The stabilization of the seven-loop numbers
\blue{79} and \blue{82} is discussed in the text.}
\label{tab:MHVNMHVdim}
\end{table}

In a previous paper~\cite{Caron-Huot:2019vjl}, three relations
between the double coproducts of the $L$ loop amplitudes and
an $(L-1)$-loop amplitude were found to hold through six loops.
These relations are:
\be
g^2 E = -2 \left( \EE^{b,m_u} + \EE^{b,m_w}\right)+E^{b,b}
+ 2\left(E^{b,m_u} + E^{b,m_w}\right) - E^{y_v,y_v} \,,
\label{CrossLoop}
\ee
and its two cyclic images.  Could there be any more similar
double coproduct relations?  From Table~\ref{tab:MHVNMHVdim}
we see that there are 78 independent double coproducts of the
six loop amplitude at weight 10, and of course 6 independent
five loop amplitudes, $\EE^{(5)}$, $E^{(5)}(u,v,w)$, $E^{(5)}(v,w,u)$,
$E^{(5)}(w,u,v)$, $\Et^{(5)}(u,v,w)$ and $\Et^{(5)}(v,w,u)$.
The span of these $78+6=84$ functions is 81-dimensional,
so the three relations encompassed by \eqn{CrossLoop}
and its two cyclic images are the only possible relations
at six/five loops.

Using the seven-loop NMHV amplitude,
we have verified that \eqn{CrossLoop} still holds at seven/six loops.
At this order, the equation is weight 12, and we do not have
a usable weight 12 basis.  So we take all 9 first coproducts
of this relation, and then use our weight 11 basis to
perform the verification, up to a constant.
Then we check the weight 12 constant at one point, $(1,1,1)$, using
the values of the double coproducts there, as described
in section~\ref{subsec:double111}.

Notice that the total number of independent double coproducts at
seven loops is \blue{79}.  This is the sum of \blue{21} for MHV,
from Table~\ref{tab:MHVdim}, and \blue{58} for NMHV, from
Table~\ref{tab:NMHVdim}; the fact that these weight 12 functions are
independent of each other can be established by taking one of the
first coproducts.  The combined number for $L\leq7$ at weight 12
is $\blue{82} = \blue{79} + \blue{6} - \blue{3}$, where the \blue{3}
corresponds to the three cross-order relations at seven/six loops.
Since all the other numbers have stabilized, it seemed likely to us
that the cross-order relation~(\ref{CrossLoop}) could hold to all loop
orders. However, it now appears that the cross-order relation~(\ref{CrossLoop}) {\it fails} at the next loop order, eight/seven~\cite{SongEtalPrivate}.

\section{Parity decomposition of amplitude coproducts and locking}
\label{sec:copparitylocking}

In Table~\ref{tab:MHVNMHVodddim} we provide the number of 
independent parity-odd $\{n,1,1,\ldots,1\}$ coproducts for the
combined system of MHV and NMHV amplitudes.
With the addition of the NMHV 7 loop amplitude,
saturation of the odd functions is now achieved all the way
through weight 9.\footnote{The \green{113} saturation is further confirmed
by the eight-loop MHV amplitude~\cite{Dixon:2023kop}.}
In addition, the double final entries are seen to saturate.
These data allow us to see cleanly that the space of hexagon
functions~\cite{Caron-Huot:2019vjl,Caron-Huot:2019bsq}
can be reduced further in size.

\renewcommand{\arraystretch}{1.25}
\begin{table}[!t]
\centering
\begin{tabular}[t]{l c c c c c c c c c c c c c c c}
\hline\hline
weight $n$
& 0 & 1 & 2 & 3 & 4 &  5 &  6 &  7 &  8 &  9 & 10 & 11 & 12 & 13 & 14
\\\hline\hline
$L=1$
& \green{0} & \green{0} & \green{0} &  &  &  &  &  &  &  &  &  &  &  & 
\\\hline
$L=2$
& \green{0} & \green{0} & \green{0} & \green{1} & \green{2}
&  &  &  &  &  &  &  &   &  &
\\\hline
$L=3$
& \green{0} & \green{0} & \green{0} & \green{1} & \green{2}
& \green{6} & \blue{2} &  &  &  &  &  &  &  &
\\\hline
$L=4$
& \green{0} & \green{0} & \green{0} & \green{1} & \green{2}
& \green{6} & \green{13} & \blue{12} & \blue{2} &  &  &  &  &  &
\\\hline
$L=5$
& \green{0} & \green{0} & \green{0} & \green{1} & \green{2}
& \green{6} & \green{13} & \green{29} & 30 & \blue{12} & \blue{2} &  &  &  &
\\\hline
$L=6$
& \green{0} & \green{0} & \green{0} & \green{1} & \green{2}
& \green{6} & \green{13} & \green{29} & \green{57} & 80 & 36 &
  \blue{12} & \blue{2}  &  &
\\\hline
$L=7$
& \green{0} & \green{0} & \green{0} & \green{1} & \green{2}
& \green{6} & \green{13} & \green{29} & \green{57} & \green{113} & 161
& 106 & \blue{37} & \blue{12} & \blue{2}
\\\hline
$L \leq 7$
& \green{0} & \green{0} & \green{0} & \green{1} & \green{2}
& \green{6} & \green{13} & \green{29} & \green{57} & \green{113} & 161
& 112 & \blue{39} & \blue{12} & \blue{2}
\\\hline\hline
\end{tabular}
\caption{Same as Table~\ref{tab:MHVNMHVdim}, but just the parity odd
$\{n,1,1,\ldots,1\}$ coproducts of the MHV and NMHV amplitudes.
This table extends Table~5 of ref.~\cite{Caron-Huot:2019bsq}.}
\label{tab:MHVNMHVodddim}
\end{table}

Starting at weight 7, the saturated number of parity-odd functions is lower
than with the previous normalization factor $\rho^\textrm{old}$, due to the locking
phenomenon mentioned in section~\ref{sec:newcosmicnorm}.  At weight 7 odd,
only one function is removed:  $\zeta_4$ multiplied by the unique
weight 3 parity-odd function, the $D=6$ scalar hexagon integral
$\tilde{\Phi}_6$.
This function must be added to the other 29, symbol-level weight 7 odd
functions with fixed coefficients.  In terms of the basis used in
refs.~\cite{Caron-Huot:2019vjl,Caron-Huot:2019bsq},
which is called $\{ {\rm YO}[7,i] \}$, $i=1,2,\ldots,30$
in the ancillary files, the smaller 29-dimensional space is
\be
\{ {\rm YO}[7,i] + c^{7{\rm o}}_{i} \, {\rm YO}[7,30] \}, \quad i=1,2,\ldots,29,
\label{new7o}
\ee
where ${\rm YO}[7,30] = \zeta_4 \, \tilde{\Phi}_6$, and
\bea
c^{7{\rm o}}_{i} &=& [
9, -12, -12, -12, -9, -9, 9, 48, -9, 3, -39, -18, -51, -6, 9,
\nonumber\\&&\hskip0.1cm
-30, 12, -21, 27, 15, 6, 3, -27, -6, 24, -30, 12, -33, -30 ]\,.
\label{shift7o}
\eea
Notice that the coefficients are all a multiple of 3.  The multiple-of-3 
property holds for all the analogous $\zeta_4$-associated
coefficients for weight 8 and 9 odd and
weight 6 and 7 even.  The locking coefficients of
${\rm YO}[9,120] = \zeta_6 \, \tilde{\Phi}_6$, encountered at weight 9 odd, are integers but not multiples of 3.
These coefficients are all provided in the ancillary file
{\tt EZsmallercoproductspace.txt}.

At weight 8 odd, two functions are removed, corresponding to
$\zeta_4$ times the two weight 4 odd functions.
At weight 9 odd, seven functions are removed, corresponding to
$\zeta_4$ times the six weight 5 odd functions, plus $\zeta_6$
times the one weight 3 odd function.
In other words, the number of independent odd functions for weights 7,8,9
in the new normalization is exactly equal to the number of consistent symbols.

Table~\ref{tab:MHVNMHVevendim} provides the corresponding numbers
in the parity-even sector.  Comparing them with the numbers
for the old amplitude normalization reveals the following:
At weight 6 even, three functions are removed, corresponding to
$\zeta_4 \, {\rm Li}_2(1-1/u_i)$.  However, the three pure logarithms
$\zeta_4 (\ln^2 a_i + 4\zeta_2)$ are still required to be independent
functions.
At weight 7 even, nine functions are removed, corresponding to
$\zeta_4$ multiplied by the weight 3 even functions containing $1-u_i$ in
their symbols, while the six functions
$\zeta_4 \ln^3 a_i + \ldots$ and $\zeta_6 \ln a_i$
are still independent functions.
(See {\tt EZsmallercoproductspace.txt}.)
With only seven-loop information, it is not yet possible to confirm this pattern
past weight 7 in the parity-even sector.

\renewcommand{\arraystretch}{1.25}
\begin{table}[!t]
\centering
\begin{tabular}[t]{l c c c c c c c c c c c c c c c}
\hline\hline
weight $n$
& 0 & 1 & 2 & 3 & 4 &  5 &  6 &  7 &  8 &  9 & 10 & 11 & 12 & 13 & 14
\\\hline\hline
$L=1$
& \green{1} & \green{3} & \blue{4} &  &  &  &  &  &  &  &  &  &  &  & 
\\\hline
$L=2$
& \green{1} & \green{3} & \green{6} & 9 & \blue{4}
&  &  &  &  &  &  &  &   &  &
\\\hline
$L=3$
& \green{1} & \green{3} & \green{6} & \green{12} & 21
& 9 & \blue{4} &  &  &  &  &  &  &  &
\\\hline
$L=4$
& \green{1} & \green{3} & \green{6} & \green{12} & \green{25}
& 44 & 37 & \blue{12} & \blue{4} &  &  &  &  &  &
\\\hline
$L=5$
& \green{1} & \green{3} & \green{6} & \green{12} & \green{25}
& \green{48} & 84 & 88 & 40 & \blue{12} & \blue{4} &  &  &  &
\\\hline
$L=6$
& \green{1} & \green{3} & \green{6} & \green{12} & \green{25}
& \green{48} & \green{89} & 159 & 198 & 99 &
  \blue{42} & \blue{12} & \blue{4}  &  &
\\\hline
$L=7$
& \green{1} & \green{3} & \green{6} & \green{12} & \green{25}
& \green{48} & \green{89} & \green{161} & 280 & 377 & 248
& 103 & \blue{42} & \blue{12} & \blue{4}
\\\hline
$L \leq 7$
& \green{1} & \green{3} & \green{6} & \green{12} & \green{25}
& \green{48} & \green{89} & \green{161} & 280 & 377 & 255
& 107 & \blue{43} & \blue{12} & \blue{4}
\\\hline\hline
\end{tabular}
\caption{Same as Table~\ref{tab:MHVNMHVdim}, but just the parity even
$\{n,1,1,\ldots,1\}$ coproducts of the MHV and NMHV amplitudes.
The number of parity-even next-to-final entries
stabilizes at $\blue{42}$ at six loops.}
\label{tab:MHVNMHVevendim}
\end{table}

Table~\ref{tab:MHVNMHVKfns} presents the number of linearly
independent $K$ functions that are generated by the coproducts 
of the MHV and NMHV amplitudes at a given
loop order.  The $K$ functions are defined to be the (parity-even)
functions that have no $y_i$ in their symbol.
Interestingly, the ``$K$-orthogonal rule'', that
the $0$ to $L-3$ coproducts of the $L$ loop amplitudes
do not contain any $K$ functions, which was observed
through 7 loops MHV (plus lower loops) in Table~6 of
ref.~\cite{Caron-Huot:2019bsq},
is now violated with the addition of the
seven loop NMHV amplitude, because the entry ``$\red{6}$'' is nonzero.
Furthermore when lower loop coproducts are added (in particular 6 loop NMHV),
this number gets increased to $\red{9}$.
It might seem impossible for the number to increase when the lower loop
coproducts are added, given that the 5 and 6 loop
amplitudes on their own contained no $K$ functions.
However, this can happen.  For example, suppose one set contains the
functions $\{Y_1,Y_2,Y_3,\ldots\}$, and a second set contains the functions
$\{Y_1+K_1,Y_2,Y_3,\ldots\}$,
where $Y_i \notin K$ are linearly independent functions
containing $y_i$ letters in their symbols, and $K_1 \in K$
has no $y_i$ letters.
Then it is possible for neither set to contain an element of $K$,
while the span of the two sets does contain an element of $K$.

\renewcommand{\arraystretch}{1.25}
\begin{table}[!t]
\centering
\begin{tabular}[t]{l c c c c c c c c c c c c c c c}
\hline\hline
weight $n$
& 0 & 1 & 2 & 3 & 4 &  5 &  6 &  7 &  8 &  9 & 10 & 11 & 12 & 13 & 14
\\\hline\hline
$L=1$
& \green{1} & \green{3} & 4 &  &  &  &  &  &  &  &  &  &  &  & 
\\\hline
$L=2$
& \green{1} & \green{3} & \green{6} & 9 & 1 &  &  &  &  &  &  &  &  &  & 
\\\hline
$L=3$
& \green{1} & \green{3} & \green{6} & \green{12} & 18 & 4 & \blue{0} &  &
&  &  &  &  &  & 
\\\hline
$L=4$
& \green{1} & \green{3} & \green{6} & \green{12} & \green{22} & 35
& 15 & \blue{0} & \blue{0} &  &  &  &  &  & 
\\\hline
$L=5$
& \green{1} & \green{3} & \green{6} & \green{12} & \green{22} & \green{39}
& 59 & 36 & \blue{0} & \blue{0} & \blue{0} &  &  &  & 
\\\hline
$L=6$
& \green{1} & \green{3} & \green{6} & \green{12} & \green{22} & \green{39}
& \green{64} & 103 & 85 & \blue{0} & \blue{0} & \blue{0} & \blue{0} &  & 
\\\hline
$L=7$
& \green{1} & \green{3} & \green{6} & \green{12} & \green{22} & \green{39}
& \green{64} & \green{105} & 160 & 158 & \red{6} &
  \blue{0} & \blue{0} & \blue{0} & \blue{0}
\\\hline
$L \leq 7$
& \green{1} & \green{3} & \green{6} & \green{12} & \green{22} & \green{39}
& \green{64} & \green{105} & 160 & 158 & \red{9} &
  \blue{0} & \blue{0} & \blue{0} & \blue{0}
\\\hline\hline
\end{tabular}
\caption{Same as Table~\ref{tab:MHVNMHVdim}, but just for the parity even
$K$ functions that do not contain $y_i$ in their symbols.
This table extends Table~6 of ref.~\cite{Caron-Huot:2019bsq}.
For loop order $L>2$, the $0$ to $L-3$ final entries of the amplitudes
do not include any $K$ functions --- until $L=7$,
where the quadruple final entries at weight 10 include 6 such functions,
or 9 functions if one also includes lower loop coproducts.}
\label{tab:MHVNMHVKfns}
\end{table}


\section{Amplitudes and multiple coproducts at
   \texorpdfstring{$(1,1,1)$}{(1,1,1)}}
\label{sec:ampcoprods111}

In this section we examine the values of the amplitudes and their
multiple coproducts at the dihedrally symmetric, finite base point,
$(u,v,w)=(1,1,1)$, where they evaluate to MZVs.
They belong to a restricted set of MZVs, $\Hhex(1,1,1)$, which
obeys a coaction principle.
In addition, there are interesting relations between the multiple coproducts
of the amplitudes at $(1,1,1)$, that hold at every loop order
through $L=7$, for which we do not yet have a complete explanation.

\subsection{Amplitudes at \texorpdfstring{$(1,1,1)$}{(1,1,1)}}
\label{subsec:amps111}

Although the lower loop amplitudes' values have been given
before~\cite{Caron-Huot:2019vjl,Caron-Huot:2019bsq},
they are shifted slightly by the new normalization~(\ref{XtoZfactor}).
Here we will present the values utilizing a non-commutative
$f$ alphabet~\cite{Brown:2011ik,Schnetz:2013hqa,HyperlogProcedures},
which makes manifest the coaction principle at the level of MZVs.
(See also Appendix A of ref.~\cite{Caron-Huot:2019bsq}.)
The letters of the alphabet are $f_{2k+1}$, $k=1,2,3,\ldots$.
We write $f_{i_1} f_{i_2} \cdots = f_{i_1,i_2,\ldots}$ as a shorthand.
We adopt the ordering convention in
refs.~\cite{Panzer:2016snt,HyperlogProcedures}
(which unfortunately is opposite to the coaction ordering
we are using elsewhere in the paper).
The coaction on MZVs includes a derivation~\cite{Brown:2011ik}
$\del_{2k+1}$ which clips off a leftmost $f_{2k+1}$ in a string of $f$ letters
if it is there; otherwise it annihilates the word.
The coaction principle at $(1,1,1)$ corresponds to stability under applying
the derivations $\del_{2k+1}$:  The action of each $\del_{2k+1}$,
$k=1,2,3,\ldots$, must give rise to a lower-weight MZV that has already
appeared.

It was shown in ref.~\cite{Caron-Huot:2019bsq} that only a restricted
set of MZVs appears among the values of the hexagon functions at $(1,1,1)$.
In the $f$ alphabet, through weight 12, these values are:
\bea
&&1\label{finalHhex111}\\
&& - \nonumber\\
&& \zeta_2 \nonumber\\
&& - \nonumber\\
&& \zeta_4 \nonumber\\
&& 5 f_5 - 2\zeta_2 f_3 \nonumber\\
&& \zeta_6 \nonumber\\
&& 7 f_7 - \zeta_2 f_5 - 3\zeta_4 f_3 \nonumber\\
&& \zeta_8 \,,\ \ 5 f_{3,5} - 2\zeta_2 f_{3,3} \nonumber\\
&& 7 f_9 - 6\zeta_4f_5 \,,\ \ 5 f_9 - 3\zeta_6 f_3,\ \ \zeta_2 f_7-\zeta_6 f_3
\nonumber\\
&& \zeta_{10} \,,\ \ 7 f_{3,7}-\zeta_2 f_{3,5}-3\zeta_4 f_{3,3}  \,,\ \
5 f_{5,5}-2\zeta_2f_{5,3}
\nonumber\\ 
&& 33 f_{11} - 20 \zeta_8 f_3\,,
\ \zeta_2 f_9 - \zeta_8 f_3\,,
\ 3 \zeta_4 f_7 - 2 \zeta_8 f_3\,,
\ 3 \zeta_6 f_5 - 2 \zeta_8 f_3\,,
\ 5 f_{3,3,5} - 2 \zeta_2 f_{3,3,3} + \frac{5611}{132} \zeta_8 f_3
\nonumber\\
&&\zeta_{12} \,,
\ 7 f_{3,9} \! - \! 6 \zeta_4 f_{3,5}\,,
\ 5 f_{3,9} \! - \! 3 \zeta_6 f_{3,3}\,,
\ \zeta_2 f_{3,7} \! - \! \zeta_6 f_{3,3}\,,
\ 7 f_{5,7} \! - \! \zeta_2 f_{5,5} \! - \! 3 \zeta_4 f_{5,3}\,,
\ 5 f_{7,5} \! - \! 2 \zeta_2 f_{7,3} \,.
\nonumber
\eea
Notice that $\zeta_3$ does not appear, and only one linear combination
out of the two possible appears at weight 5, namely $5 f_5 - 2\zeta_2 f_3$.  These two facts, and the coaction principle, dictate that at weight 8, only $\zeta_8$
and $5 f_{3,5} - 2\zeta_2 f_{3,3}$ can appear.  The first one, $\zeta_8$,
like any even Riemann zeta value $\zeta_{2k}$,
gives nothing nontrivial (lower weight) under the coaction, so it is
always allowed by the coaction principle.  The second weight 8 MZV,
$5 f_{3,5} - 2\zeta_2 f_{3,3}$, is allowed because $\del_5$ annihilates it
(consistent with the absence of $f_3=\zeta_3$ at weight 3 in
\eqn{finalHhex111}), and because
$\del_3 (5 f_{3,5} - 2\zeta_2 f_{3,3}) = 5 f_{5} - 2\zeta_2 f_{3}$ lands
on the one linear combination appearing at weight 5.

In the ancillary file {\tt ftoMZV.txt} to ref.~\cite{Caron-Huot:2019bsq},
the conversions between the general $f$ word and more standard
representations of MZVs are given through weight 14.
Here we list just the combinations through weight 11
appearing in \eqn{finalHhex111}, beyond $f_{2k+1} = \zeta_{2k+1}$:
\bea
5 f_{3,5} - 2\zeta_2 f_{3,3}
  &=& \zeta_{5,3} + 5\zeta_3\zeta_5 - \zeta_2 (\zeta_3)^2 \,,
\nonumber\\
7 f_{3,7} - \zeta_2 f_{3,5} - 3 \zeta_4 f_{3,3}
  &=& \frac{1}{2} \zeta_{7,3} - \frac{1}{5} \zeta_2 \zeta_{5,3}
     + 7 \zeta_3 \zeta_7 + \frac{3}{2} (\zeta_5)^2
     - \zeta_2 \zeta_3 \zeta_5 - \frac{3}{2} \zeta_4 (\zeta_3)^2 \,,
\nonumber\\
5 f_{5,5} - 2 \zeta_2 f_{5,3}
   &=& \frac{2}{5} \zeta_2 \zeta_{5,3} + \frac{5}{2} (\zeta_5)^2 \,,
\nonumber\\
5 f_{3,3,5} - 2 \zeta_2 f_{3,3,3} + \frac{5611}{132} \zeta_8 f_{3}
   &=& - \zeta_{5,3,3} + \zeta_3 \zeta_{5,3}
     + \frac{5}{2} (\zeta_3)^2 \zeta_5 - \frac{1}{3} \zeta_2 (\zeta_3)^3
     - 45 \zeta_2 \zeta_9 - 3 \zeta_4 \zeta_7
\nonumber\\
&&\hskip0.0cm\null
     + \frac{5}{2} \zeta_6 \zeta_5 + \frac{5611}{132} \zeta_8 \zeta_3 \,.
\label{ftozetaMinimal}
\eea

In the new normalization and in the $f$ alphabet,
the values of the MHV amplitude at $(1,1,1)$ through seven loops are,
\bea
\EE^{(1)}(1,1,1) &=& 0 \,,
\label{EZMHVfg1_111}\\
\EE^{(2)}(1,1,1) &=& - 9 \, \zeta_4 \,,
\label{EZMHVfg2_111}\\
\EE^{(3)}(1,1,1) &=& 121 \, \zeta_6 \,,
\label{EZMHVfg3_111}\\
\EE^{(4)}(1,1,1) &=&  - \frac{6381}{4} \, \zeta_8
+ 24 \, \Bigl[ 5 f_{3,5} - 2 \zeta_2 f_{3,3} \Bigr] \,,
\label{EZMHVfg4_111}\\
\EE^{(5)}(1,1,1) &=& \frac{222069}{10} \, \zeta_{10}
- 384 \, \Bigl[ 7 f_{3,7} - \zeta_2 f_{3,5} - 3 \zeta_4 f_{3,3} \Bigr]
- 312 \, \Bigl[ 5  f_{5,5} - 2  \zeta_2  f_{5,3} \Bigr] \,,
\label{EZMHVfg5_111}
\eea
\bea
\EE^{(6)}(1,1,1) &=& - \frac{10709056285}{33168} \zeta_{12}
\nonumber\\ &&\null\hskip0.0cm
+ 2244 \, \Bigl[ 7 f_{3,9} - 6 \zeta_4 f_{3,5} \Bigr]
+ 6564 \,\Bigl[ 5 f_{3,9} - 3 \zeta_6 f_{3,3} \Bigr]\nonumber\\
&&\null\hskip0.0cm
- 3072 \, \Bigl[ \zeta_2 f_{3,7} - \zeta_6 f_{3,3} \Bigr]
+ 5328 \, \Bigl[ 7 f_{5,7} - \zeta_2 f_{5,5} - 3 \zeta_4 f_{5,3} \Bigr]
\nonumber\\
&&\null\hskip0.0cm
+ 4224 \, \Bigl[ 5 f_{7,5} - 2 \zeta_2 f_{7,3} \Bigr]
\,, \label{EZMHVfg6_111}
\eea
\bea
\EE^{(7)}(1,1,1) &=& \frac{7113137749}{5040}\zeta_{14}
- 63968 \Bigl[ 5 f_{9,5} - 2 \zeta_2 f_{9,3} \Bigr]
- 77952 \Bigl[ 7 f_{7,7} - \zeta_2 f_{7,5} - 3 \zeta_4 f_{7,3} \Bigr]
\nonumber\\
&&\null\hskip0.0cm
- 34716 \Bigl[ 7 f_{5,9} - 6 \zeta_4 f_{5,5} \Bigr]
- 95916 \Bigl[ 5 f_{5,9} - 3 \zeta_6 f_{5,3} \Bigr]
+ 44640 \Bigl[ \zeta_2 f_{5,7} - \zeta_6 f_{5,3} \Bigr]
\nonumber\\
&&\null\hskip0.0cm
- \frac{413920}{11} \Bigl[ 33 f_{3,11} - 20 \zeta_8 f_{3,3} \Bigr]
+ 28000 \Bigl[ \zeta_2 f_{3,9} - \zeta_8 f_{3,3} \Bigr]
\nonumber\\
&&\null\hskip0.0cm
+ 61824 \Bigl[ 3 \zeta_4 f_{3,7} - 2 \zeta_8 f_{3,3} \Bigr]
+ 72456 \Bigl[ 3 \zeta_6 f_{3,5} - 2 \zeta_8 f_{3,3} \Bigr]
\nonumber\\
&&\null\hskip0.0cm
- 4992 \Bigl[ 5 f_{3,3,3,5} - 2 \zeta_2 f_{3,3,3,3}
            + \frac{5611}{132} \zeta_8 f_{3,3} \Bigr]
\,. \label{EZMHVfg7_111}
\eea

The parity-odd part of the NMHV amplitude vanishes at $(1,1,1)$.
The values of the parity even part are
\bea
E^{(1)}(1,1,1) &=& - 2 \, \zeta_2 \,,
\label{EZfg1_111}\\
E^{(2)}(1,1,1) &=& 27 \, \zeta_4 \,,
\label{EZfg2_111}\\
E^{(3)}(1,1,1) &=& - \frac{667}{2} \, \zeta_6 \,,
\label{EZfg3_111}\\
E^{(4)}(1,1,1) &=&   \frac{52297}{12} \, \zeta_8
- 24 \, \Bigl[ 5 f_{3,5} - 2 \zeta_2 f_{3,3} \Bigr] \,,
\label{EZfg4_111}\\
E^{(5)}(1,1,1) &=& - \frac{2425143}{40} \, \zeta_{10}
+ 528  \, \Bigl[ 7 f_{3,7} - \zeta_2 f_{3,5} - 3 \zeta_4 f_{3,3} \Bigr]
+ 384  \,  \Bigl[ 5 f_{5,5} - 2 \zeta_2 f_{5,3} \Bigr]\,,~~~
\label{EZfg5_111}
\eea
\bea
E^{(6)}(1,1,1) &=& \frac{29595149527}{33168} \zeta_{12}
- 4644 \, \Bigl[ 7 f_{3,9}-6\zeta_4 f_{3,5} \Bigr]
- 11412 \,\Bigl[ 5 f_{3,9}-3 \zeta_6 f_{3,3} \Bigr]\nonumber\\
&&\null\hskip0.0cm
+ 5664 \, \Bigl[ \zeta_2 f_{3,7} - \zeta_6 f_{3,3} \Bigr]
- 8928 \, \Bigl[ 7 f_{5,7} - \zeta_2 f_{5,5} - 3 \zeta_4 f_{5,3} \Bigr]
\nonumber\\
&&\null\hskip0.0cm
- 6528 \, \Bigl[ 5 f_{7,5} - 2 \zeta_2f_{7,3} \Bigr]
\,, \label{EZfg6_111}
\eea
and finally the new seven-loop NMHV value is,
\bea
E^{(7)}(1,1,1) &=& - \frac{32002112053}{10080}\zeta_{14}
+ 126416 \Bigl[ 5 f_{9,5} - 2 \zeta_2 f_{9,3} \Bigr]
+ 161184 \Bigl[ 7 f_{7,7} - \zeta_2 f_{7,5} - 3 \zeta_4 f_{7,3} \Bigr]
\nonumber\\
&&\null\hskip0.0cm
+ 84336 \Bigl[ 7 f_{5,9} - 6 \zeta_4 f_{5,5} \Bigr]
+ 202272 \Bigl[ 5 f_{5,9} - 3 \zeta_6 f_{5,3} \Bigr]
- 101472 \Bigl[ \zeta_2 f_{5,7} - \zeta_6 f_{5,3} \Bigr]
\nonumber\\
&&\null\hskip0.0cm
+ \frac{1099712}{11} \Bigl[ 33 f_{3,11} - 20 \zeta_8 f_{3,3} \Bigr]
- 73696 \Bigl[ \zeta_2 f_{3,9} - \zeta_8 f_{3,3} \Bigr]
\nonumber\\
&&\null\hskip0.0cm
- 188400 \Bigl[ 3 \zeta_4 f_{3,7} - 2 \zeta_8 f_{3,3} \Bigr]
- 191108 \Bigl[ 3 \zeta_6 f_{3,5} - 2 \zeta_8 f_{3,3} \Bigr]
\nonumber\\
&&\null\hskip0.0cm
+ 15360 \Bigl[ 5 f_{3,3,3,5} - 2 \zeta_2 f_{3,3,3,3}
            + \frac{5611}{132} \zeta_8 f_{3,3} \Bigr]
\,.
\label{EZfg7_111}
\eea
Although the rational-number coefficients do not change much from
Appendix A of ref.~\cite{Caron-Huot:2019bsq}, they do tend
to be slightly simpler with the new normalization.

As noted previously~\cite{Caron-Huot:2019vjl},
the sum $\Sigma^{(L)} = \EE^{(L)}+E^{(L)}$ (not to be confused with the MRK function $\Sigma$) has somewhat simpler coefficients at this point:
\bea
\Sigma^{(1)}(1,1,1) &=& - 2 \, \zeta_2 \,,
\label{SigmaZg1_111}\\
\Sigma^{(2)}(1,1,1) &=& 18 \, \zeta_4 \,,
\label{SigmaZg2_111}\\
\Sigma^{(3)}(1,1,1) &=& - \frac{425}{2} \, \zeta_6 \,,
\label{SigmaZg3_111}\\
\Sigma^{(4)}(1,1,1) &=&  \frac{16577}{6} \, \zeta_8 \,,
\label{SigmaZg4_111}\\
\Sigma^{(5)}(1,1,1) &=& - \frac{1536867}{40} \, \zeta_{10}
+ 144 \, \Bigl[ 7 f_{3,7} - \zeta_2 f_{3,5} - 3 \zeta_4 f_{3,3} \Bigr]
+  72 \, \Bigl[ 5  f_{5,5} - 2  \zeta_2  f_{5,3} \Bigr] \,,~~~
\label{SigmaZg5_111}
\eea
\bea
\Sigma^{(6)}(1,1,1) &=& \frac{3147682207}{5528} \, \zeta_{12}
\nonumber\\ &&\null\hskip0.0cm
- 2400 \, \Bigl[ 7 f_{3,9}-6\zeta_4 f_{3,5} \Bigr]
- 4848 \,\Bigl[ 5 f_{3,9}-3 \zeta_6 f_{3,3} \Bigr]\nonumber\\
&&\null\hskip0.0cm
+ 2592 \, \Bigl[ \zeta_2 f_{3,7} - \zeta_6 f_{3,3} \Bigr]
- 3600 \, \Bigl[ 7 f_{5,7} - \zeta_2 f_{5,5} - 3 \zeta_4 f_{5,3} \Bigr]
\nonumber\\
&&\null\hskip0.0cm
- 2304 \, \Bigl[ 5 f_{7,5} - 2 \zeta_2f_{7,3} \Bigr] \,,
\label{SigmaZg6_111}
\eea
\bea
\Sigma^{(7)}(1,1,1) &=& - \frac{3555167311}{2016} \zeta_{14}
+ 62448 \Bigl[ 5 f_{9,5} - 2 \zeta_2 f_{9,3} \Bigr]
+ 83232 \Bigl[ 7 f_{7,7} - \zeta_2 f_{7,5} - 3 \zeta_4 f_{7,3} \Bigr]
\nonumber\\
&&\null\hskip0.0cm
+ 49620 \Bigl[ 7 f_{5,9} - 6 \zeta_4 f_{5,5} \Bigr]
+ 106356 \Bigl[ 5 f_{5,9} - 3 \zeta_6 f_{5,3} \Bigr]
- 56832 \Bigl[ \zeta_2 f_{5,7} - \zeta_6 f_{5,3} \Bigr]
\nonumber\\
&&\null\hskip0.0cm
+ \frac{685792}{11} \Bigl[ 33 f_{3,11} - 20 \zeta_8 f_{3,3} \Bigr]
- 45696 \Bigl[ \zeta_2 f_{3,9} - \zeta_8 f_{3,3} \Bigr]
\nonumber\\
&&\null\hskip0.0cm
- 126576 \Bigl[ 3 \zeta_4 f_{3,7} - 2 \zeta_8 f_{3,3} \Bigr]
- 118652 \Bigl[ 3 \zeta_6 f_{3,5} - 2 \zeta_8 f_{3,3} \Bigr]
\nonumber\\
&&\null\hskip0.0cm
+ 10368 \Bigl[ 5 f_{3,3,3,5} - 2 \zeta_2 f_{3,3,3,3}
            + \frac{5611}{132} \zeta_8 f_{3,3} \Bigr]
\,.
\label{Sigmag7_111}
\eea
The coefficients of $\Sigma$ do not seem to get appreciably
simpler in the new normalization.  We provide $\EE^{(L)}(1,1,1)$, $E^{(L)}(1,1,1)$ and $\Sigma^{(L)}(1,1,1)$ in computer-readable form in the ancillary file {\tt MHVNMHVValuesAt111.txt}.

In Table~\ref{tab:MHV111numerics} we give the numerical values of
$\EE^{(L)}(1,1,1)$ in the old normalization of
refs.~\cite{Caron-Huot:2019vjl,Caron-Huot:2019bsq}
and in the new normalization of this paper.
In Table~\ref{tab:NMHV111numerics} we provide the same results
for the parity-even NMHV components, $E^{(L)}(1,1,1)$.

\begin{table}[!t]
\begin{center}
\begin{tabular}{|l|c|c|c|}
\hline\hline
$L$ & $\EE^{(L)\,{\rm old}}(1,1,1)$ & $\EE^{(L)}(1,1,1)$
    & $\EE^{(L)}(1,1,1)/\EE^{(L-1)}(1,1,1)$ \\
\hline\hline
1  &     0             &     0             & -- \\
2  & $-$10.82323233    &   $-$9.740909103  & -- \\
3  &    140.0542282    &      123.0985105  & $-$12.63727124 \\
4  & $-$1739.676012    &   $-$1508.319855  & $-$12.25294968 \\
5  &    22323.08805    &      19196.41476  & $-$12.72701854 \\
6  & $-$296128.1116    &   $-$253379.3985  & $-$13.19930840 \\
7  &    4033754.616    &      3440841.651  & $-$13.57980038 \\
\hline\hline
\end{tabular}
\caption{\label{tab:MHV111numerics} The value of the $L$-loop MHV
amplitude at $(u,v,w)=(1,1,1)$, in the old and new cosmic normalizations.
We also give the ratio to the previous loop order in the new
normalization.}
\end{center}
\end{table}

In both tables, we give the ratios of successive loop orders.
The relative stability of these ratios is a signature of
the finite radius of convergence of the perturbative series in
planar $\cN=4$ SYM~\cite{Dixon:2014voa,Dixon:2015iva}.
In the case of the cusp anomalous dimension~\cite{Beisert:2006ez},
the radius of convergence in terms of $g^2$ is $1/16$, and so
the successive loop order ratio approaches $-16$.
The ratios in Tables~\ref{tab:MHV111numerics} and \ref{tab:NMHV111numerics}
have a roughly similar rate of approach to $-16$.
For $\EE^{(L)}(1,1,1)$, the approach is slightly slower with the
new normalization than the old one, but for $E^{(L)}(1,1,1)$ it is slightly
faster.

\begin{table}[!t]
\begin{center}
\begin{tabular}{|l|c|c|c|}
\hline\hline
$L$ & $E^{(L)\,{\rm old}}(1,1,1)$ & $E^{(L)}(1,1,1)$
    & $E^{(L)}(1,1,1)/E^{(L-1)}(1,1,1)$ \\
\hline\hline
1  & $-$3.289868134    &   $-$3.289868134  & -- \\
2  &    28.14040408    &      29.22272731  & $-$8.882643961 \\
3  & $-$318.7674928    &   $-$339.2839112  & $-$11.61027537 \\
4  &    3953.108762    &      4282.418244  & $-$12.62193138 \\
5  & $-$51557.57460    &   $-$56641.16726  & $-$13.22644451 \\
6  &    695884.0913    &      773433.5720  & $-$13.65497234 \\
7  & $-$9629828.899    &   $-$10808938.73  & $-$13.97526448 \\
\hline\hline
\end{tabular}
\caption{\label{tab:NMHV111numerics} The value of the $L$-loop NMHV
amplitude at $(u,v,w)=(1,1,1)$, in the old and new cosmic normalizations.
We also give the ratio to the previous loop order in the new
normalization.}
\end{center}
\end{table}

In Table~\ref{tab:RV111numerics} we provide the values of the
successive loop-order ratios for the remainder function and the
(scheme-independent) ratio function at $(1,1,1)$.  These ratios approach $-16$
somewhat faster than the ones for $\EE$ and $E$.  The ratio
function behavior is the fastest, and is a bit more uniform
than the remainder function.

\begin{table}[!t]
\begin{center}
\begin{tabular}{|l|c|c|}
\hline\hline
$L$ & $\RR^{(L)}(1,1,1)/\RR^{(L-1)}(1,1,1)$
    & $V^{(L)}(1,1,1)/V^{(L-1)}(1,1,1)$ \\
\hline\hline
2  &  --               &  $-$11.84352528 \\
3  &  $-$14.00817703   &  $-$12.68949137 \\
4  &  $-$13.17610387   &  $-$13.29869571 \\
5  &  $-$13.41847467   &  $-$13.75038322 \\
6  &  $-$13.74727284   &  $-$14.08711650 \\
7  &  $-$14.02904016   &  $-$14.34240581 \\
\hline\hline
\end{tabular}
\caption{\label{tab:RV111numerics} Successive loop order ratios
for the MHV remainder function and for the ratio function at $(1,1,1)$
through seven loops.}
\end{center}
\end{table}

\subsection{Amplitude single coproducts at \texorpdfstring{$(1,1,1)$}{(1,1,1)}}
\label{subsec:single111}

In the rest of this section we study the subspace of multiple zeta values
explored by evaluating the single, double and triple coproducts
at $(1,1,1)$, and we list linear relations obeyed by these coproducts
through seven loops.  It may be possible to prove these relations using
linear relations between coproducts that are valid for all $(u,v,w)$,
plus branch cut conditions and
the extra dihedral relations valid at $(1,1,1)$ (because this point
is dihedrally symmetric).  However, we have not attempted to separate
out which relations are provable in this way, except for the single
coproducts and the MHV double coproducts.

First consider the $\{2L-1,1\}$ first coproducts of the amplitudes.
In the MHV case it is easy to see that all such coproducts must
vanish at $(1,1,1)$.  A coproduct must be parity even to be nonvanishing,
so this leaves $\EE^{u_i}$ and $\EE^{1-u_i}$, which are all related to
each other by dihedral symmetry and the MHV final-entry conditions
$\EE^{u_i} = -\EE^{1-u_i}$.  Finally, $\EE^{1-u_i}(1,1,1) = 0$ by the
branch-cut condition on even coproducts,
which can be evaluated directly at
$(1,1,1)$~\cite{Dixon:2013eka,Caron-Huot:2019bsq}.
This proves that
\be
\EE^{s_k}(1,1,1) = 0,  \qquad \forall s_k \in {\cal L}_\text{hex} \,,
\label{MHVsinglevanish111}
\ee
i.e.~that all the MHV $\{2L-1,1\}$ coproducts vanish at $(1,1,1)$.

What about the NMHV $\{2L-1,1\}$ coproducts?  When we use
the NMHV final-entry conditions~(\ref{dlnfinalentries}),
along with dihedral symmetry and the even coproduct branch-cut condition,
we find the following relations:
\bea
\Et^{y_u}(1,1,1) &=& \Et^{y_v}(1,1,1) = \Et^{y_w}(1,1,1) = 0, 
\nn\\
E^{1-u}(1,1,1) &=& E^{1-v}(1,1,1) = E^{1-w}(1,1,1) = 0,
\nn\\
E^{u}(1,1,1) &=& E^{w}(1,1,1) = - E^{v}(1,1,1).
\label{NMHVSingleCoproducts111}
\eea
So at this stage there could be at most one independent value.

However, there is also a spurious-pole condition,
\be
\Bigl[ E(u,v,w) - E(w,u,v) + \Et(u,v,w) - \Et(w,u,v) \Bigr]
\Big|_{w\to1,\ u,v\ \rm{fixed}} = 0,
\label{spurpole}
\ee
which holds near the point $(1,1,1)$.
This condition comes from regions where the four-bracket
$\langle 2456\rangle$ vanishes, since it appears in the denominator of the
five-brackets $(i)$ in \eqn{NMHVEform}.
It was used in bootstrapping the NMHV amplitude
through four loops~\cite{Dixon:2011nj,Dixon:2014iba,Dixon:2015iva}
(but not at five to seven loops because it seems to be subsumed
by the Steinmann relations).
If we take the $u$ derivative of \eqn{spurpole}, and then take the limit
$u,v\to1$, imposing also \eqn{NMHVSingleCoproducts111}, and dihedral
symmetry, we find that
\be
0 = E^u(1,1,1) - E^u(w,u,v)\Big|_{(u,v,w)\to(1,1,1)}
  = E^u(1,1,1) - E^v(1,1,1)
  = 2 E^u(1,1,1)\,.
\label{spurpole111}
\ee
Hence the spurious-pole condition~(\ref{spurpole}), together with
the final-entry conditions and dihedral symmetry, requires that
all NMHV $\{2L-1,1\}$ coproducts vanish at $(1,1,1)$,
\be
E^{s_k}(1,1,1) = \Et^{s_k}(1,1,1) = 0,
\qquad \forall s_k \in {\cal L}_\text{hex} \,.
\label{NMHVsinglevanish111}
\ee
This vanishing, together with the MHV vanishing~(\ref{MHVsinglevanish111}),
means that we get no information from the amplitudes
about the space of MZVs in $\Hhex(1,1,1)$ at odd weight $w$,
until the loop order such that $w = 2L-3$, not $2L-1$.

\subsection{Amplitude double coproducts at \texorpdfstring{$(1,1,1)$}{(1,1,1)}}
\label{subsec:double111}

Dihedral symmetry and the general double-final entry conditions in
section~\ref{subsec:MHVdoublefinalentry} also highly constrain the
MHV double coproducts at $(1,1,1)$.
For example, one of the integrability equations for any function $F$
is
\be
F^{u,1-v} - F^{1-v,u} = - F^{y_w,y_u} + F^{y_u,y_w} \,.
\label{integ1}
\ee
If $F$ is dihedrally symmetric, like $\EE$, then the right-hand side of
\eqn{integ1} vanishes at $(1,1,1)$, as does $F^{1-v,u}$ by the branch-cut
condition.
Thus $0 = \EE^{u,1-v}(1,1,1) = - \EE^{u,v}(1,1,1)$,
where we have also used the final-entry
condition for $\EE$.  Furthermore, using this relation and dihedral symmetry,
the $\bar{Q}$ relation~(\ref{MHVQbarEven3}) can be rewritten as
\be
\EE^{y_u,y_v}(1,1,1) = \EE^{y_u,y_u}(1,1,1) \,.
\label{MHVQbarEven3NEW}
\ee
Combining these relations, all of the double coproducts of the MHV
amplitudes at $(1,1,1)$ either vanish or can be expressed in terms
of $\EE^{u,u}(1,1,1)$ and $\EE^{y_u,y_u}(1,1,1)$:
\bea
\EE^{u,1-v}(1,1,1) &=& \EE^{u,v}(1,1,1)
= \EE^{1-u,v}(1,1,1) = \EE^{1-u,u}(1,1,1) = 0,
\label{MHVDoubleCoproducts111A}\\
\EE^{u,1-u}(1,1,1) &=& - \EE^{u,u}(1,1,1), \label{MHVDoubleCoproducts111B}\\
\EE^{y_u,y_v}(1,1,1) &=& \EE^{y_u,y_u}(1,1,1),
\label{MHVDoubleCoproducts111C}
\eea
including also the dihedral images of these relations,
and the vanishing of parity-odd double coproducts.
Hence to specify all MHV double coproducts at $(1,1,1)$ it is enough
to tabulate $\EE^{u,u}(1,1,1)$ and $\EE^{y_u,y_u}(1,1,1)$
from 1 to 7 loops.  In the $f$ alphabet they are given by,
\bea
\EE^{(1)\, u,u}(1,1,1) &=& - 1, \label{EMHV1uu}\\
\EE^{(2)\, u,u}(1,1,1) &=&  2 \, \zeta_2 \,, \label{EMHV2uu}\\
\EE^{(3)\, u,u}(1,1,1) &=& - 21 \, \zeta_4 \,, \label{EMHV3uu}\\
\EE^{(4)\, u,u}(1,1,1) &=& \frac{425}{2} \, \zeta_6 \,, \label{EMHV4uu}\\
\EE^{(5)\, u,u}(1,1,1) &=& - \frac{9591}{4} \, \zeta_8
+ 16 \, \Bigl[ 5 f_{3,5} - 2 \zeta_2 f_{3,3} \Bigr]
\,, \label{EMHV5uu}\\
\EE^{(6)\, u,u}(1,1,1) &=& \frac{1198667}{40} \, \zeta_{10}
- 352 \, \Bigl[ 7 f_{3,7} - \zeta_2 f_{3,5} - 3 \zeta_4 f_{3,3} \Bigr]
- 256 \,  \Bigl[ 5 f_{5,5} - 2 \zeta_2 f_{5,3} \Bigr]
\,,~~~~ \label{EMHV6uu}\\
\EE^{(7)\, u,u}(1,1,1) &=& - \frac{41184375511}{99504} \, \zeta_{12}
+ 3016 \, \Bigl[ 7 f_{3,9}-6\zeta_4 f_{3,5} \Bigr]
+ 7624 \,\Bigl[ 5 f_{3,9}-3 \zeta_6 f_{3,3} \Bigr]\nonumber\\
&&\null\hskip0.0cm
- 3840 \, \Bigl[ \zeta_2 f_{3,7} - \zeta_6 f_{3,3} \Bigr]
+ 6272 \, \Bigl[ 7 f_{5,7} - \zeta_2 f_{5,5} - 3 \zeta_4 f_{5,3} \Bigr]
\nonumber\\
&&\null\hskip0.0cm
+ 4832 \, \Bigl[ 5 f_{7,5} - 2 \zeta_2f_{7,3} \Bigr]
\,, \label{EMHV7uu}
\eea
and

\bea
\EE^{(1)\, y_u,y_u}(1,1,1) &=& 0, \label{EMHV1yuyu}\\
\EE^{(2)\, y_u,y_u}(1,1,1) &=& - 2\,\zeta_2 \,, \label{EMHV2yuyu}\\
\EE^{(3)\, y_u,y_u}(1,1,1) &=& 42 \, \zeta_4 \,, \label{EMHV3yuyu}\\
\EE^{(4)\, y_u,y_u}(1,1,1) &=& - \frac{1151}{2} \, \zeta_6 \,, \label{EMHV4yuyu}\\
\EE^{(5)\, y_u,y_u}(1,1,1) &=& \frac{23741}{3} \, \zeta_8
- 56 \, \Bigl[ 5 f_{3,5} - 2 \zeta_2 f_{3,3} \Bigr]
\,, \label{EMHV5yuyu}\\
\EE^{(6)\, y_u,y_u}(1,1,1) &=& - \frac{4552039}{40} \, \zeta_{10}
+ 1088 \, \Bigl[ 7 f_{3,7} - \zeta_2 f_{3,5} - 3 \zeta_4 f_{3,3} \Bigr]
+ 1064 \,  \Bigl[ 5 f_{5,5} - 2 \zeta_2 f_{5,3} \Bigr]
\,, \nonumber\\
&~& \label{EMHV6yuyu}\\
\EE^{(7)\, y_u,y_u}(1,1,1) &=& \frac{85695597061}{49752} \, \zeta_{12}
- 8516 \, \Bigl[ 7 f_{3,9}-6\zeta_4 f_{3,5} \Bigr]
- 21764 \,\Bigl[ 5 f_{3,9}-3 \zeta_6 f_{3,3} \Bigr]\nonumber\\
&&\null\hskip0.0cm
+ 10560 \, \Bigl[ \zeta_2 f_{3,7} - \zeta_6 f_{3,3} \Bigr]
- 22672 \, \Bigl[ 7 f_{5,7} - \zeta_2 f_{5,5} - 3 \zeta_4 f_{5,3} \Bigr]
\nonumber\\
&&\null\hskip0.0cm
- 20512 \, \Bigl[ 5 f_{7,5} - 2 \zeta_2f_{7,3} \Bigr]
\,. \label{EMHV7yuyu}
\eea

We have not performed a similar analysis of final-entry, dihedral
and spurious-pole relations for the NMHV double coproducts.
However, empirically through seven loops we find that at $(1,1,1)$
all of them can be expressed as loop-independent
rational linear combinations of just three values,
$E^{u,u}(1,1,1)$, $E^{u,v}(1,1,1)$ and $E^{y_u,y_u}(1,1,1)$.
The relations are:
\bea
E^{u,w}(1,1,1) &=& - E^{v,u}(1,1,1)
= - \frac{1}{3} E^{u,u}(1,1,1) - \frac{4}{3} E^{u,v}(1,1,1),
\label{NMHVDoubleCoproducts111A}\\
E^{u,1-u}(1,1,1) &=& - E^{u,u}(1,1,1) - E^{u,v}(1,1,1),
\label{NMHVDoubleCoproducts111B}\\
E^{v,1-u}(1,1,1) &=& - E^{u,1-w}(1,1,1)
= - \frac{1}{3} E^{u,u}(1,1,1) - \frac{1}{3} E^{u,v}(1,1,1),
\label{NMHVDoubleCoproducts111C}\\
E^{v,v}(1,1,1) &=& - E^{u,v}(1,1,1),
\label{NMHVDoubleCoproducts111D}\\
E^{y_u,y_w}(1,1,1) &=& E^{y_v,y_u}(1,1,1) = E^{y_u,y_u}(1,1,1),
\label{NMHVDoubleCoproducts111E}\\
E^{y_u,y_v}(1,1,1) &=& E^{y_v,y_v}(1,1,1)  
= \frac{1}{3} E^{u,u}(1,1,1) + \frac{1}{3} E^{u,v}(1,1,1) + E^{y_u,y_u}(1,1,1),
\label{NMHVDoubleCoproducts111F}\\
\Et^{u,y_u}(1,1,1) &=& \Et^{v,y_u}(1,1,1) = \Et^{u,y_w}(1,1,1)
\nonumber\\
&=& \Et^{y_u,u}(1,1,1) = \Et^{y_v,u}(1,1,1) = \Et^{y_w,u}(1,1,1)
\nonumber\\
&=& \Et^{y_u,1-w}(1,1,1) = \Et^{y_v,1-w}(1,1,1)
= \Et^{y_w,1-w}(1,1,1)\nonumber\\
&=& - \frac{1}{3} E^{u,u}(1,1,1) - \frac{1}{3} E^{u,v}(1,1,1),
\label{NMHVDoubleCoproducts111G}\\
\Et^{u,y_v}(1,1,1) &=& 2 \, \Et^{u,y_u}(1,1,1),
\label{NMHVDoubleCoproducts111H}
\eea
with all other cases either vanishing or related by dihedral symmetry.

So in the NMHV case we just need to provide three sets of values
through seven loops:
\bea
E^{(1)\, u,u}(1,1,1) &=& - 1, \label{E1uu}\\
E^{(2)\, u,u}(1,1,1) &=&  3 \, \zeta_2 \,, \label{E2uu}\\
E^{(3)\, u,u}(1,1,1) &=& - 42 \, \zeta_4 \,, \label{E3uu}\\
E^{(4)\, u,u}(1,1,1) &=& \frac{2061}{4} \, \zeta_6 \,,\label{E4uu}\\
E^{(5)\, u,u}(1,1,1) &=& - \frac{81071}{12} \, \zeta_8
+ 48  \, \Bigl[ 5 f_{3,5} - 2 \zeta_2 f_{3,3} \Bigr]
\,, \label{E5uu}\\
E^{(6)\, u,u}(1,1,1) &=& \frac{7625797}{80} \, \zeta_{10}
- 1096 \, \Bigl[ 7 f_{3,7} - \zeta_2 f_{3,5} - 3 \zeta_4 f_{3,3} \Bigr]
-  788 \,  \Bigl[ 5 f_{5,5} - 2 \zeta_2 f_{5,3} \Bigr]
\,, \nonumber\\
&~& \label{E6uu}\\
E^{(7)\, u,u}(1,1,1) &=& - \frac{11964336857}{8292} \, \zeta_{12}
+ 9764 \, \Bigl[ 7 f_{3,9}-6\zeta_4 f_{3,5} \Bigr]
+ 24836 \,\Bigl[ 5 f_{3,9}-3 \zeta_6 f_{3,3} \Bigr]\nonumber\\
&&\null\hskip0.0cm
- 12544 \, \Bigl[ \zeta_2 f_{3,7} - \zeta_6 f_{3,3} \Bigr]
+ 19448 \, \Bigl[ 7 f_{5,7} - \zeta_2 f_{5,5} - 3 \zeta_4 f_{5,3} \Bigr]
\nonumber\\
&&\null\hskip0.0cm
+ 14392 \, \Bigl[ 5 f_{7,5} - 2 \zeta_2f_{7,3} \Bigr]
\,, \label{E7uu}
\eea
\bea
E^{(1)\, u,v}(1,1,1) &=& 1, \label{E1uv}\\
E^{(2)\, u,v}(1,1,1) &=&  - 6 \, \zeta_2 \,, \label{E2uv}\\
E^{(3)\, u,v}(1,1,1) &=& 105 \, \zeta_4 \,, \label{E3uv}\\
E^{(4)\, u,v}(1,1,1) &=& - \frac{2721}{2} \, \zeta_6 \,, \label{E4uv}\\
E^{(5)\, u,v}(1,1,1) &=& \frac{218453}{12} \, \zeta_8
- 168 \, \Bigl[ 5 f_{3,5} - 2 \zeta_2 f_{3,3} \Bigr]
\,, \label{E5uv}\\
E^{(6)\, u,v}(1,1,1) &=& - \frac{10437773}{40} \, \zeta_{10}
+ 3808 \, \Bigl[ 7 f_{3,7} - \zeta_2 f_{3,5} - 3 \zeta_4 f_{3,3} \Bigr]
+ 2624 \,  \Bigl[ 5 f_{5,5} - 2 \zeta_2 f_{5,3} \Bigr]
\,, \nonumber\\
&~& \label{E6uv}\\
E^{(7)\, u,v}(1,1,1) &=& \frac{133437699937}{33168} \, \zeta_{12}
- 33788 \, \Bigl[ 7 f_{3,9}-6\zeta_4 f_{3,5} \Bigr]
- 86300 \,\Bigl[ 5 f_{3,9}-3 \zeta_6 f_{3,3} \Bigr]\nonumber\\
&&\null\hskip0.0cm
+ 44032 \, \Bigl[ \zeta_2 f_{3,7} - \zeta_6 f_{3,3} \Bigr]
- 64736 \, \Bigl[ 7 f_{5,7} - \zeta_2 f_{5,5} - 3 \zeta_4 f_{5,3} \Bigr]
\nonumber\\
&&\null\hskip0.0cm
- 46096 \, \Bigl[ 5 f_{7,5} - 2 \zeta_2f_{7,3} \Bigr]
\,, \label{E7uv}
\eea
and
\bea
E^{(1)\, y_u,y_u}(1,1,1) &=& 0, \label{E1yuyu}\\
E^{(2)\, y_u,y_u}(1,1,1) &=&  \zeta_2 \,, \label{E2yuyu}\\
E^{(3)\, y_u,y_u}(1,1,1) &=& - 27 \, \zeta_4 \,, \label{E3yuyu}\\
E^{(4)\, y_u,y_u}(1,1,1) &=& \frac{1695}{4} \, \zeta_6 \,, \label{E4yuyu}\\
E^{(5)\, y_u,y_u}(1,1,1) &=& - \frac{12637}{2} \, \zeta_8
+ 40 \, \Bigl[ 5 f_{3,5} - 2 \zeta_2 f_{3,3} \Bigr]
\,, \label{E5yuyu}\\
E^{(6)\, y_u,y_u}(1,1,1) &=& \frac{1536283}{16} \, \zeta_{10}
- 920 \, \Bigl[ 7 f_{3,7} - \zeta_2 f_{3,5} - 3 \zeta_4 f_{3,3} \Bigr]
- 660 \,  \Bigl[ 5 f_{5,5} - 2 \zeta_2 f_{5,3} \Bigr]
\,, \nonumber\\
&~& \label{E6yuyu}\\
E^{(7)\, y_u,y_u}(1,1,1) &=& - \frac{149988739843}{99504} \, \zeta_{12}
+ 8376 \, \Bigl[ 7 f_{3,9}-6\zeta_4 f_{3,5} \Bigr]
+ 21000 \,\Bigl[ 5 f_{3,9}-3 \zeta_6 f_{3,3} \Bigr]\nonumber\\
&&\null\hskip0.0cm
- 10528 \, \Bigl[ \zeta_2 f_{3,7} - \zeta_6 f_{3,3} \Bigr]
+ 15832 \, \Bigl[ 7 f_{5,7} - \zeta_2 f_{5,5} - 3 \zeta_4 f_{5,3} \Bigr]
\nonumber\\
&&\null\hskip0.0cm
+ 11256 \, \Bigl[ 5 f_{7,5} - 2 \zeta_2f_{7,3} \Bigr]
\,. \label{E7yuyu}
\eea
All of the above double coproducts at $(1,1,1)$ are provided in computer-readable form in the ancillary file {\tt MHVNMHVDoubleCoproductsAt111.txt}.

The set of five MHV and NMHV double coproducts given above is enough to span
the even-weight elements of $\Hhex(1,1,1)$ through weight 10.
At weight 12, $\Hhex(1,1,1)$ is six dimensional.
One could try to span it by adjoining the 6 loop amplitudes
$\EE^{(6)}(1,1,1)$ and $E^{(6)}(1,1,1)$ to
\be
\{ \EE^{(7)\, u,u}(1,1,1), \, \EE^{(7)\, y_u,y_u}(1,1,1),
  E^{(7)\, u,u}(1,1,1), \, E^{(7)\, u,v}(1,1,1), \, E^{(7)\, y_u,y_u}(1,1,1) \} \,.
\label{MHVNMHV7dcset}
\ee
However, thanks to the cross-order relation~(\ref{CrossLoop}),
the NMHV amplitude $E^{(6)}(1,1,1)$ is not independent of the seven-loop
double coproducts~(\ref{MHVNMHV7dcset}).
On the other hand, we also find that the MHV amplitude $\EE^{(6)}(1,1,1)$
can be written as a linear combination of the elements
of this set, albeit with complicated rational-number coefficients,
and the linear relation is not obeyed at lower loop orders.
This suggested to us that the weight 12 space $\Hhex_{12}(1,1,1)$ may have a
\emph{dropout}~\cite{Caron-Huot:2019bsq}, and be only five-dimensional.
A simple five-dimensional subspace which contains all the seven-loop
double coproducts and six-loop amplitudes with integer coefficients
(except for $\zeta_{12}$) is:
\bea
\Hhex_{12}(1,1,1) &=& \Bigl\{ \zeta_{12},\
7 f_{3,9}-6\zeta_4 f_{3,5}
  + \frac{1}{3} \Bigl[ 7 f_{5,7} - \zeta_2 f_{5,5} - 3 \zeta_4 f_{5,3} \Bigr],\ 
\nonumber\\&&\hskip0.5cm\null
7 \, \Bigl[ 5 f_{3,9}-3 \zeta_6 f_{3,3} \Bigr]
  + \frac{5}{3} \Bigl[ 7 f_{5,7} - \zeta_2 f_{5,5} - 3 \zeta_4 f_{5,3} \Bigr],\ 
\zeta_2 f_{3,7} - \zeta_6 f_{3,3}\,,\
\nonumber\\&&\hskip0.5cm\null
3 \, \Bigl[ 5 f_{3,9}-3 \zeta_6 f_{3,3} \Bigr]
- \Bigl[ 5 f_{7,5} - 2 \zeta_2f_{7,3} \Bigr] \Bigr\} \,.
\label{Short12Basis}
\eea
This was the first case of an MZV dropout (not forced by the coaction
principle) at even weight.  This dropout was confirmed by analysis~\cite{Dixon:2023kop} of the 8 loop MHV amplitude, which gives rise to 10 different quadruple coproducts at weight 12, all of which lie in the five-dimensional subspace~(\ref{Short12Basis}).
Furthermore, all of the higher-weight constants in coproducts of the 9 loop MHV amplitude~\cite{Anthropic9loops} are consistent with this subspace, further validating eq.~(\ref{Short12Basis}).

\subsection{Amplitude triple coproducts at \texorpdfstring{$(1,1,1)$}{(1,1,1)}}
\label{subsec:triple111}

Finally we discuss the values of the amplitudes'
triple coproducts at $(1,1,1)$.  For the MHV amplitude, we find
empirically the following relations:
\bea
\EE^{u,u,u}(1,1,1) &=& \EE^{v,v,u}(1,1,1) = - \EE^{v,w,u}(1,1,1)
= \EE^{y_u,y_u,u}(1,1,1) = \EE^{y_u,y_v,u}(1,1,1) \nn\\
&=& \EE^{y_v,y_u,u}(1,1,1) = \EE^{y_v,y_v,u}(1,1,1) = \EE^{y_v,y_w,u}(1,1,1)
= \EE^{y_u,u,y_u}(1,1,1) \nn\\
&=& \EE^{y_v,u,y_u}(1,1,1) = \EE^{u,y_u,y_u}(1,1,1) = \EE^{u,y_v,y_u}(1,1,1),
\label{MHVtriplerelations}
\eea
where we omitted giving: values with $1-u$ in the final entry,
which are of course related by $\EE^{1-u}=-\EE^u$;
values related by the total dihedral symmetry of the MHV amplitude;
and vanishing values.  Thus all MHV triple coproducts are either $0$ or
$\pm \EE^{u,u,u}(1,1,1)$.  The values of $\EE^{u,u,u}(1,1,1)$ through seven loops
are:
\bea
\EE^{(1)\, u,u,u}(1,1,1) &=& 0, \label{EMHV1uuu}\\
\EE^{(2)\, u,u,u}(1,1,1) &=& 0, \label{EMHV2uuu}\\
\EE^{(3)\, u,u,u}(1,1,1) &=& 0, \label{EMHV3uuu}\\
\EE^{(4)\, u,u,u}(1,1,1) &=&
2 \, \Bigl[ 5 f_{5} - 2 \zeta_2 f_{3} \Bigr]
\,, \label{EMHV4uuu}\\
\EE^{(5)\, u,u,u}(1,1,1) &=&
- 32 \, \Bigl[ 7 f_{7} - \zeta_2 f_{5} - 3 \zeta_4 f_{3} \Bigr]
\,, \label{EMHV5uuu}\\
\EE^{(6)\, u,u,u}(1,1,1) &=& 187 \, \Bigl[ 7 f_{9} - 6 \zeta_4 f_{5} \Bigr]
+ 547 \, \Bigl[ 5 f_{9} - 3 \zeta_6 f_{3} \Bigr]
- 256 \, \Bigl[ \zeta_2 f_{7} - \zeta_6 f_{3} \Bigr]
\,, \label{EMHV6uuu}
\eea
\bea
\EE^{(7)\, u,u,u}(1,1,1) &=&
- \frac{103480}{33} \, \Bigl[ 33 f_{11} - 20 \zeta_8 f_{3} \Bigr] 
+ \frac{7000}{3} \, \Bigl[ \zeta_2 f_{9} - \zeta_8 f_{3} \Bigr] 
+ 5152 \, \Bigl[ 3 \zeta_4 f_{7} - 2 \zeta_8 f_{3} \Bigr]
\nonumber\\&&\hskip0.0cm\null
+ 6038 \, \Bigl[ 3 \zeta_6 f_{5} - 2 \zeta_8 f_{3} \Bigr] 
- 416 \, \Bigl[ 5 f_{3,3,5} - 2 \zeta_2 f_{3,3,3}
              + \frac{5611}{132} \zeta_8 f_{3} \Bigr] 
\,. \label{EMHV7uuu}
\eea
The NMHV triple coproducts at $(1,1,1)$ can all be expressed as
loop-independent integer linear combinations of just three quantities:
\be
  c_1 \, E^{u,u,u}(1,1,1)
+ c_2 \, E^{u,y_u,y_v}(1,1,1)
+ c_3 \, \Et^{u,1-w,y_u}(1,1,1).
\label{EEttriplecomb}
\ee
Also, the one independent MHV triple coproduct, $\EE^{u,u,u}(1,1,1)$,
is of this form, with $c_1 = 0$, $c_2 = -2$, $c_3 = -3$.

The values of the independent triple coproducts are:
\bea
E^{(1)\, u,u,u}(1,1,1) &=& 0, \label{E1uuu}\\
E^{(2)\, u,u,u}(1,1,1) &=& 0, \label{E2uuu}\\
E^{(3)\, u,u,u}(1,1,1) &=& 0, \label{E3uuu}\\
E^{(4)\, u,u,u}(1,1,1) &=&
\frac{3}{2} \, \Bigl[ 5 f_{5} - 2 \zeta_2 f_{3} \Bigr]
\,, \label{E4uuu}\\
E^{(5)\, u,u,u}(1,1,1) &=&
- 23 \, \Bigl[ 7 f_{7} - \zeta_2 f_{5} - 3 \zeta_4 f_{3} \Bigr]
\,, \label{E5uuu}\\
E^{(6)\, u,u,u}(1,1,1) &=& \frac{601}{4} \, \Bigl[ 7 f_{9} - 6 \zeta_4 f_{5} \Bigr]
+ \frac{1453}{4} \, \Bigl[ 5 f_{9} - 3 \zeta_6 f_{3} \Bigr]
- 158 \, \Bigl[ \zeta_2 f_{7} - \zeta_6 f_{3} \Bigr]
\,, \label{E6uuu}
\eea
\bea
E^{(7)\, u,u,u}(1,1,1) &=& 
- \frac{55720}{33} \, \Bigl[ 33 f_{11} - 20 \zeta_8 f_{3} \Bigr] 
+ 1038 \, \Bigl[ \zeta_2 f_{9} - \zeta_8 f_{3} \Bigr] 
+ 4601 \, \Bigl[ 3 \zeta_4 f_{7} - 2 \zeta_8 f_{3} \Bigr]
\nonumber\\&&\hskip0.0cm\null
+ \frac{57265}{12} \, \Bigl[ 3 \zeta_6 f_{5} - 2 \zeta_8 f_{3} \Bigr] 
- 48 \, \Bigl[ 5 f_{3,3,5} - 2 \zeta_2 f_{3,3,3}
              + \frac{5611}{132} \zeta_8 f_{3} \Bigr] 
\,, \label{E7uuu}
\eea
\bea
E^{(1)\, u,y_u,y_v}(1,1,1) &=& 0, \label{E1uyuyv}\\
E^{(2)\, u,y_u,y_v}(1,1,1) &=& 0, \label{E2uyuyv}\\
E^{(3)\, u,y_u,y_v}(1,1,1) &=& 0, \label{E3uyuyv}\\
E^{(4)\, u,y_u,y_v}(1,1,1) &=&
- \, \Bigl[ 5 f_{5} - 2 \zeta_2 f_{3} \Bigr]
\,, \label{E4uyuyv}\\
E^{(5)\, u,y_u,y_v}(1,1,1) &=&
14 \, \Bigl[ 7 f_{7} - \zeta_2 f_{5} - 3 \zeta_4 f_{3} \Bigr]
\,, \label{E5uyuyv}\\
E^{(6)\, u,y_u,y_v}(1,1,1) &=&
- \frac{107}{2} \, \Bigl[ 7 f_{9} - 6 \zeta_4 f_{5} \Bigr]
- \frac{419}{2} \, \Bigl[ 5 f_{9} - 3 \zeta_6 f_{3} \Bigr]
+ 96 \, \Bigl[ \zeta_2 f_{7} - \zeta_6 f_{3} \Bigr]
\,,~~~~ \label{E6uyuyv}
\eea
\bea
E^{(7)\, u,y_u,y_v}(1,1,1) &=& 
\frac{25066}{33} \, \Bigl[ 33 f_{11} - 20 \zeta_8 f_{3} \Bigr] 
- \frac{1892}{3} \, \Bigl[ \zeta_2 f_{9} - \zeta_8 f_{3} \Bigr] 
- 414 \, \Bigl[ 3 \zeta_4 f_{7} - 2 \zeta_8 f_{3} \Bigr]~~~~
\nonumber\\&&\hskip0.0cm\null
- \frac{6625}{6} \, \Bigl[ 3 \zeta_6 f_{5} - 2 \zeta_8 f_{3} \Bigr] 
+ 112 \, \Bigl[ 5 f_{3,3,5} - 2 \zeta_2 f_{3,3,3}
              + \frac{5611}{132} \zeta_8 f_{3} \Bigr] 
\,, \label{E7uyuyv}
\eea
and
\bea
\Et^{(1)\, u,1-w,y_u}(1,1,1) &=& 0, \label{Et1yomwyu}\\
\Et^{(2)\, u,1-w,y_u}(1,1,1) &=& 0, \label{Et2yomwyu}\\
\Et^{(3)\, u,1-w,y_u}(1,1,1) &=& 0, \label{Et3yomwyu}\\
\Et^{(4)\, u,1-w,y_u}(1,1,1) &=& 0, \label{Et4yomwyu}\\
\Et^{(5)\, u,1-w,y_u}(1,1,1) &=&
\frac{4}{3} \, \Bigl[ 7 f_{7} - \zeta_2 f_{5} - 3 \zeta_4 f_{3} \Bigr]
\,, \label{Et5yomwyu}\\
\Et^{(6)\, u,1-w,y_u}(1,1,1) &=&
- \frac{80}{3}  \, \Bigl[ 7 f_{9} - 6 \zeta_4 f_{5} \Bigr]
- \frac{128}{3} \, \Bigl[ 5 f_{9} - 3 \zeta_6 f_{3} \Bigr]
+ \frac{64}{3} \, \Bigl[ \zeta_2 f_{7} - \zeta_6 f_{3} \Bigr]
\,,~~~~ \label{Et6yomwyu}
\eea
\bea
\Et^{(7)\, u,1-w,y_u}(1,1,1) &=& 
\frac{53348}{99} \, \Bigl[ 33 f_{11} - 20 \zeta_8 f_{3} \Bigr] 
- \frac{1072}{3} \, \Bigl[ \zeta_2 f_{9} - \zeta_8 f_{3} \Bigr] 
\nonumber\\&&\hskip0.0cm\null
- \frac{4324}{3} \, \Bigl[ 3 \zeta_4 f_{7} - 2 \zeta_8 f_{3} \Bigr]
- \frac{11489}{9} \, \Bigl[ 3 \zeta_6 f_{5} - 2 \zeta_8 f_{3} \Bigr] 
\nonumber\\&&\hskip0.0cm\null
+ 64 \, \Bigl[ 5 f_{3,3,5} - 2 \zeta_2 f_{3,3,3}
              + \frac{5611}{132} \zeta_8 f_{3} \Bigr] 
\,. \label{Et7yomwyu}
\eea
We provide the values of the integers $c_i$ for all the MHV and
NMHV triple coproducts in the ancillary file {\tt MHVNMHVTripleCoproductsAt111.txt}.
The set of NMHV triple coproducts given above is enough to span
the odd-weight elements of $\Hhex(1,1,1)$ through weight 9.
At weight 11, there are only three independent NMHV triple coproducts
from seven loops, which is not enough to span the five-dimensional
$\Hhex_{11}(1,1,1)$.


\section{Kinematic limits}
\label{sec:Numerics}

The amplitudes are very complicated for general $(u,v,w)$, but simplify
drastically on various lines, where we will plot them.  


\subsection{NMHV at the origin}
\label{sec:NMHVorigin}

Motivated by the all-orders proposal in ref.~\cite{Basso:2020xts},
which was inspired by formulas for the logarithm of the MHV amplitude
at the origin given in ref.~\cite{Caron-Huot:2019vjl},
we describe the behavior of the NMHV amplitude at the origin,
$u,v,w \to 0$,
through seven loops.\footnote{%
See also ref.~\cite{Chestnov:2020ifg}.}

Here we present the ratio function $V(u,v,w)$ as it approaches
the origin along the diagonal, i.e.~$u=v=w \to 0$.  Because of its
flip antisymmetry, $\Vt(w,v,u)=-\Vt(u,v,w)$, the parity-odd part
$\Vt$ vanishes on the diagonal.
The result for $V$ is a polynomial of degree $2L$ in $\ell \equiv \ln u$:
\bea
V^{(1)}(u,u,u) &\sim&
\ell^2 + \z2
\,, \label{originV1uuu}\\
V^{(2)}(u,u,u) &\sim& 
\frac{1}{4} \ell^4 - 6 \z2 \ell^2 + 2 \z3 \ell  - \frac{53}{4} \z4
\,, \label{originV2uuu}\\
V^{(3)}(u,u,u) &\sim& 
\frac{1}{36} \ell^6 - \frac{41}{12} \z2 \ell^4 + \z3 \ell^3
+ \frac{419}{4} \z4 \ell^2 + ( - 6 \z2 \z3 - 16 \z5) \ell
\nonumber\\&&\hskip0.0cm\null
+ \frac{2589}{16} \z6 - 2 (\z3)^2
\,, \label{originV3uuu}\\
V^{(4)}(u,u,u) &\sim& 
\frac{1}{576} \ell^8 - \frac{43}{72} \z2 \ell^6 + \frac{1}{6} \z3 \ell^5
+ \frac{557}{6} \z4 \ell^4
+ \Bigl( - \frac{23}{3} \z5 - \frac{32}{3} \z2 \z3 \Bigr) \ell^3
\nonumber\\&&\hskip0.0cm\null
+ \Bigl( - \frac{21971}{16} \z6 + \frac{1}{2} (\z3)^2 \Bigr) \ell^2
 + \Bigl(150 \z7 + 54 \z2 \z5 + \frac{121}{2} \z3 \z4 \Bigr) \ell
\nonumber\\&&\hskip0.0cm\null
 - \frac{131867}{64} \z8 + 6 \z2 (\z3)^2 + 44 \z3 \z5
\,, \label{originV4uuu}\\
V^{(5)}(u,u,u) &\sim& 
\frac{1}{14400} \ell^{10} - \frac{49}{960} \z2 \ell^8 + \frac{1}{72} \z3 \ell^7
+ \frac{1987}{90} \z4 \ell^6
+ \Bigl( - \frac{37}{12} \z2 \z3 - \frac{5}{4} \z5 \Bigr) \ell^5
\nonumber\\&&\hskip0.0cm\null
+ \Bigl( \frac{1}{4} (\z3)^2 - \frac{156983}{96} \z6 \Bigr) \ell^4
+ \Bigl( \frac{253}{3} \z2 \z5 + \frac{722}{3} \z3 \z4 + 69 \z7 \Bigr) \ell^3
\nonumber\\&&\hskip0.0cm\null
+ \Bigl( \frac{3439655}{192} \z8 - \frac{7}{2} \z2 (\z3)^2 - 8 \z3 \z5 \Bigr)
  \ell^2
\nonumber\\&&\hskip0.0cm\null
+ \Bigl( - 13 (\z3)^3 - 1568 \z9 - \frac{1195}{2} \z4 \z5
         - \frac{1971}{4} \z6 \z3 - 546 \z2 \z7 \Bigr) \ell
\nonumber\\&&\hskip0.0cm\null
- \frac{137}{2} \z4 (\z3)^2 - 260 (\z5)^2 - 124 \z2 \z3 \z5 - 480 \z3 \z7
+ \frac{34785661}{1280} \z{10}
\,, \label{originV5uuu}
\eea
\bea
V^{(6)}(u,u,u) &\sim& 
\frac{1}{518400} \ell^{12} - \frac{7}{2700} \z2 \ell^{10}
+ \frac{1}{1440} \z3 \ell^9 + \frac{27539}{11520} \z4 \ell^8
+ \Bigl( - \frac{37}{360} \z5 - \frac{11}{30} \z2 \z3 \Bigr) \ell^7
\nonumber\\&&\hskip0.0cm\null
+ \Bigl( \frac{23}{720} (\z3)^2 - \frac{2815189}{5760} \z6 \Bigr) \ell^6
+ \Bigl( \frac{661}{60} \z7 + \frac{1411}{60} \z2 \z5
       + \frac{12121}{120} \z3 \z4 \Bigr) \ell^5
\nonumber\\&&\hskip0.0cm\null
+ \Bigl( \frac{61136711}{2304} \z8 - \frac{33}{8} \z2 (\z3)^2
       - \frac{47}{12} \z3 \z5 \Bigr) \ell^4
\nonumber\\&&\hskip0.0cm\null
+ \Bigl( - \frac{55}{9} (\z3)^3 - \frac{6272}{9} \z9
         - \frac{11657}{6} \z4 \z5 - \frac{88051}{24} \z6 \z3
         - \frac{2324}{3} \z2 \z7 \Bigr) \ell^3
\nonumber\\&&\hskip0.0cm\null
+ \Bigl( 62 \z2 \z3 \z5 - \frac{76362589}{320} \z{10} + 18 (\z5)^2
       + 33 \z4 (\z3)^2 + 88 \z3 \z7 \Bigr) \ell^2
\nonumber\\&&\hskip0.0cm\null
+ \Bigl( 17640 \z{11} + \frac{21307}{4} \z5 \z6 + 6479 \z4 \z7
       + \frac{18032}{3} \z2 \z9 + \frac{386143}{96} \z3 \z8
\nonumber\\&&\hskip0.6cm\null
       + 361 (\z3)^2 \z5 + \frac{160}{3} \z2 (\z3)^3 \Bigr) \ell
\nonumber\\&&\hskip0.0cm\null
+ \frac{10161}{16} \z6 (\z3)^2 + 643 \z2 (\z5)^2
+ \frac{2839}{2} \z4 \z3 \z5 + 1346 \z2 \z3 \z7 + 5974 \z5 \z7
\nonumber\\&&\hskip0.0cm\null
+ 5488 \z3 \z9 + \frac{59}{4} (\z3)^4
- \frac{260482572977}{707584} \z{12}
\,, \label{originV6uuu}
\eea
and
\bea
V^{(7)}(u,u,u) &\sim& 
\frac{1}{25401600} \ell^{14} - \frac{317}{3628800} \z2 \ell^{12}
+ \frac{1}{43200} \z3 \ell^{11} + \frac{25421}{172800} \z4 \ell^{10}
\nonumber\\&&\hskip0.0cm\null
+ \Bigl( - \frac{103}{4320} \z2 \z3 - \frac{11}{2160} \z5 \Bigr) \ell^9
+ \Bigl( - \frac{20593213}{322560} \z6 + \frac{1}{480} (\z3)^2 \Bigr) \ell^8
\nonumber\\&&\hskip0.0cm\null
+ \Bigl( \frac{247}{90} \z2 \z5 + \frac{7529}{480} \z3 \z4
       + \frac{161}{180} \z7 \Bigr) \ell^7
\nonumber\\&&\hskip0.0cm\null
+ \Bigl( - \frac{569}{720} \z2 (\z3)^2 - \frac{7}{15} \z3 \z5
         + \frac{36415801}{3840} \z8 \Bigr) \ell^6
\nonumber\\&&\hskip0.0cm\null
+ \Bigl( - \frac{62407}{80} \z4 \z5 - \frac{4924}{45} \z9
         - \frac{361}{360} (\z3)^3 - \frac{1943531}{960} \z6 \z3
         - \frac{4191}{20} \z2 \z7 \Bigr) \ell^5
\nonumber\\&&\hskip0.0cm\null
+ \Bigl( \frac{229}{6} \z3 \z7 + \frac{1905}{16} \z4 (\z3)^2
         - \frac{2147370161}{5120} \z{10} + 11 (\z5)^2
         + \frac{271}{4} \z2 \z3 \z5 \Bigr) \ell^4
\nonumber\\&&\hskip0.0cm\null
+ \Bigl( \frac{1267}{18} \z2 (\z3)^3 + \frac{1009}{6} (\z3)^2 \z5
         + \frac{72547}{4} \z4 \z7 + \frac{30530815}{576} \z3 \z8
         + \frac{71416}{9} \z2 \z9
\nonumber\\&&\hskip0.6cm\null
         + 7620 \z{11} + \frac{481045}{16} \z5 \z6 \Bigr) \ell^3
\nonumber\\&&\hskip0.0cm\null
+ \Bigl( - 272 \z5 \z7 - 203 \z2 (\z5)^2 + \frac{1243}{16} \z6 (\z3)^2
         - \frac{3248}{3} \z3 \z9 + \frac{2296048985311}{707584} \z{12}
\nonumber\\&&\hskip0.6cm\null
         - \frac{133}{12} (\z3)^4 - \frac{1347}{2} \z4 \z3 \z5
         - 716 \z2 \z3 \z7 \Bigr) \ell^2
\nonumber\\&&\hskip0.0cm\null
+ \Bigl( - \frac{20274677}{640} \z3 \z{10} - 70200 \z{11} \z2
         - 3550 \z3 (\z5)^2 - \frac{1850}{3} \z4 (\z3)^3
\nonumber\\&&\hskip0.6cm\null
         - \frac{247029}{4} \z6 \z7 - \frac{2320735}{48} \z5 \z8
         - \frac{225064}{3} \z4 \z9 - 209088 \z{13}
\nonumber\\&&\hskip0.6cm\null
         - 1521 \z2 (\z3)^2 \z5 - 3579 (\z3)^2 \z7 \Bigr) \ell
\nonumber\\&&\hskip0.0cm\null
- \frac{192361}{32} \z8 (\z3)^2 - \frac{14661}{2} \z4 (\z5)^2
- 65520 \z3 \z{11} - \frac{212800}{3} \z5 \z9 - \frac{2036}{3} (\z3)^3 \z5
\nonumber\\&&\hskip0.0cm\null
- \frac{959}{12} \z2 (\z3)^4 - 35700 (\z7)^2
+ \frac{2188974380599}{430080} \z{14} - \frac{108979}{8} \z6 \z3 \z5
\nonumber\\&&\hskip0.0cm\null
- 15562 \z4 \z3 \z7 - \frac{46480}{3} \z2 \z3 \z9 - 14138 \z2 \z5 \z7
\,. \label{originV7uuu}
\eea
We have found patterns for some of the leading terms in these
results to all loop orders:
\bea
V^{(L)}(u,u,u) &\sim& \frac{1}{(L!)^2} \, \ell^{2L}
- \frac{8 L^2 - 11 L + 2}{(L-1)! L!} \, \zeta_2 \, \ell^{2L-2}
+ \frac{2}{(L-2)!(L-1)!} \, \zeta_3 \, \ell^{2L-3}
\nonumber\\&&\hskip0.0cm\null
+ \frac{320 L^4 - 1520 L^3 + 2425 L^2 - 1425 L+84}{4 (L-2)! L!} \, \zeta_4 \, \ell^{2L-4}
\nonumber\\&&\hskip0.0cm\null
- \frac{2 (7 L-5)}{(L-3)!(L-1)!} \, \zeta_5 \, \ell^{2L-5}
- \frac{4 (4 L^2 - 15 L + 12)}{(L-3)!(L-1)!} \, \zeta_2 \zeta_3 \, \ell^{2L-5}
\nonumber\\&&\hskip0.0cm\null
+ {\cal O}(\ell^{2L-6}).
\label{originVLuuu}
\eea
Note that the leading $1/(L!)^2 \ell^{2L}$ dependence resembles the series
expansion of a Bessel function, whereas in the MHV case it is $1/(L!) \times\ell^{2L}$, an exponential which becomes quadratic
 in $\ell$ after taking the logarithm.  Note also that the $\zeta_4$ coefficient is obtained by fitting a quartic polynomial with five coefficients to six nonzero data points, so there is only one nontrivial prediction at seven loops; that is, the pattern for the $\zeta_4$ coefficient is not as solid as the patterns for the other terms in eq.~(\ref{originVLuuu}).  It would particularly benefit from an eight-loop check.

We provide the general origin behavior of $V(u,v,w)$,
as $u,v,w\to0$ with arbitrary ratios between them,
in the ancillary file {\tt VVtorigin.txt}.
They are polynomials in $\ln u$, $\ln v$, and $\ln w$,
with coefficients that are Riemann zeta values, $\zeta_n$.
Overall, the polynomials have degree $2L$ at $L$ loops,
but the maximum degree in any individual $\ln u_i$ is $L$,
consistent with the general structure of the OPE~\cite{Alday:2010ku}. 


\subsection{The line \texorpdfstring{$(u,u,1)$}{(u,u,1)}}
\label{subsec:lineuu1}

On the line $(u,v,w)=(u,u,1)$, the hexagon symbol alphabet
${\cal L}_\text{hex}$ collapses to just two letters, $\{u,1-u\}$.
All hexagon functions on this line become harmonic
polylogarithms (HPLs)~\cite{Remiddi:1999ew} $H_{\vec{a}}(1-u)$, with
$a_i \in \{0,1\}$. Parity-odd functions such as $\tilde E$ vanish on
this line. From the symmetries of $E$ and $\EE$, we have
\bea
&E(u,u,1)=E(1,u,u) \, ,\\
&\EE(u,u,1)=\EE(u,1,u)=\EE(1,u,u)\,.
\eea
Hence only $E(u,u,1)$, $E(u,1,u)$, and $\EE(u,u,1)$ represent
independent functions.  In the ancillary files
\texttt{EZg\_uu1\_u1u\_lin.txt} and \texttt{EZMHVg\_uu1\_lin.txt},
we provide these functions through seven loops in the new normalization,
in four different linearized HPL representations, which can be used
to series expand around $u=0,1,\infty$ using e.g.~ref.~\cite{Duhr:2019tlz}.
(Results in the old normalization, absent the seven-loop NMHV result,
were provided in the ancillary file \texttt{SixGluonHPLLines.m}
for refs.~\cite{Caron-Huot:2019vjl,Caron-Huot:2019bsq}.)

\begin{figure}
\begin{center}
\includegraphics[width=5.9in]{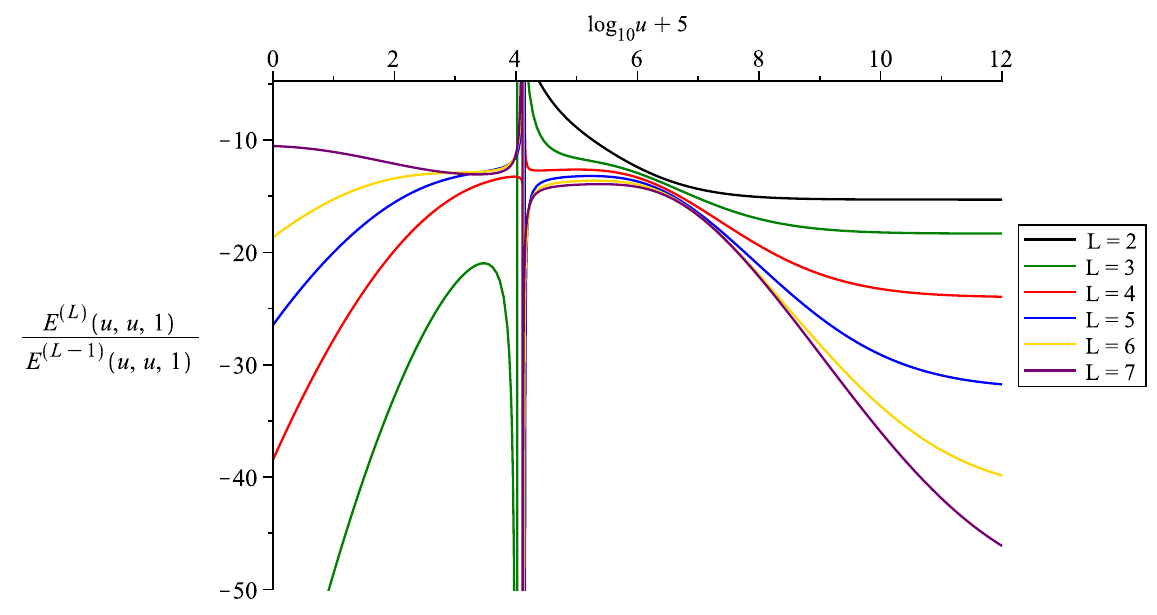}
\end{center}
\caption{$E^{(L)}(u,u,1)/E^{(L-1)}(u,u,1)$ evaluated at successive loop orders. As there are points where $E^{(L-1)}(u,u,1)=0$ in this interval, the plot diverges at those points.}
\label{fig:euu1}
\end{figure}

\begin{figure}
\begin{center}
\includegraphics[width=5.9in]{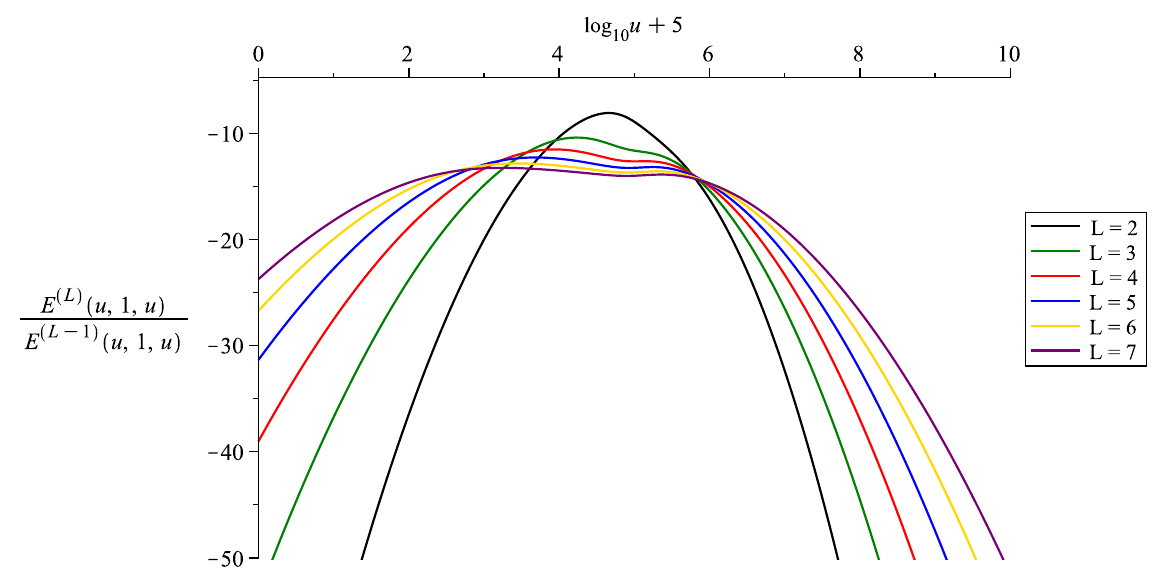}
\end{center}
\caption{$E^{(L)}(u,1,u)/E^{(L-1)}(u,1,u)$ evaluated at successive loop orders.}
\label{fig:eu1u}
\end{figure}

We plot $E(u,u,1)$ and $E(u,1,u)$ in figures \ref{fig:euu1} and
\ref{fig:eu1u}, respectively, through seven loops, as ratios of successive
loop orders.
For $u$ between $0.3$ and $10$, the ratios flatten out more and more with each additional loop, and they appear to be steadily
approaching the cusp value, $\Gamma_{\rm cusp}^{(L)}/\Gamma_{\rm cusp}^{(L-1)} \to -16$ as $L \to \infty$.  Near $u=0.1$ for $E(u,u,1)$, and for
$u$ between 0.1 and 1 for $\EE(u,u,1)$, there is a dip/spike feature, which
is simply because each function crosses zero at a slightly different value
of $u$.  For $u\rightarrow 0$ and $u\rightarrow\infty$, the ratios no longer
display the expected radius of convergence. They either diverge logarithmically
at different rates or, for the example of $E(u,u,1)$ as $u\to\infty$, they
approach constant values that do not have the same ratio of $-16$ between
loop orders.

\vfill\eject

\vfill\eject

\subsection{The line \texorpdfstring{$(u,1,1)$}{(u,1,1)}}

We can also study the line on which $(u,v,w)=(u,1,1)$. As in the previous subsection, hexagon functions can here be expressed in terms of harmonic polylogarithms. The symmetries of $E$, $\Et$, and $\EE$ give,
\bea
&E(u,1,1)=E(1,1,u), \\
&\Et(u,1,1)=-\Et(1,1,u),\\
&\Et(1,v,1)=0, \\
&\EE(u,1,1)=\EE(1,1,u)=\EE(1,u,1).
\eea
Thus, on this line we can express all NMHV functions in terms of $E(u,1,1)$, $E(1,v,1)$, and $\Et(u,1,1)$. We provide these functions in the ancillary file \texttt{EZg\_uu1\_u1u\_lin.txt}.

\begin{figure}
\begin{center}
\includegraphics[width=5.9in]{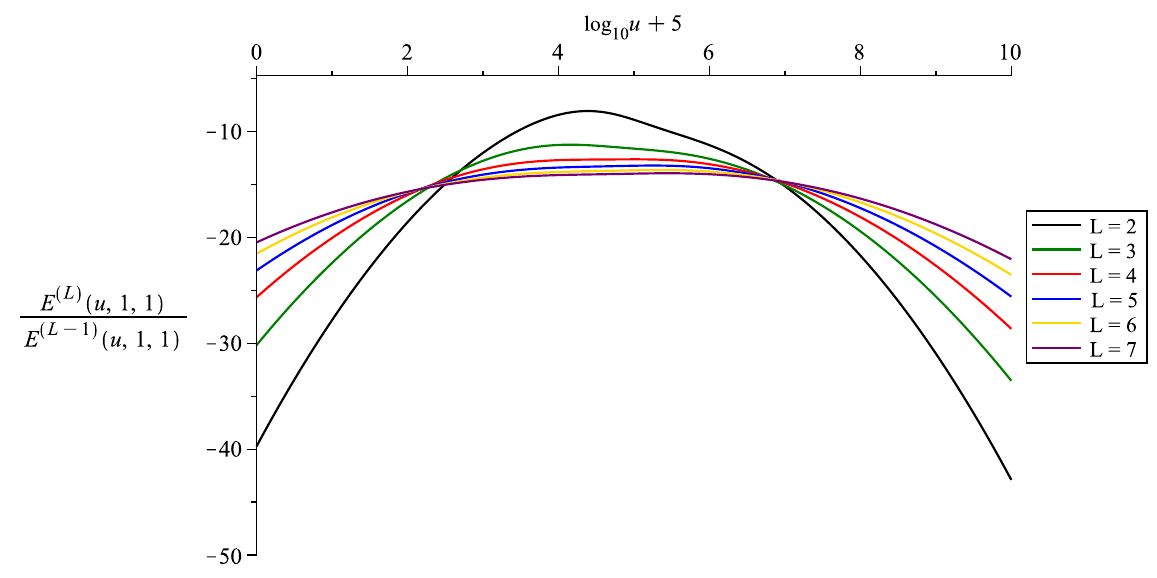}
\end{center}
\caption{$E^{(L)}(u,1,1)/E^{(L-1)}(u,1,1)$ evaluated at successive loop orders.}
\label{fig:eu11}
\end{figure}

\begin{figure}
\begin{center}
\includegraphics[width=5.9in]{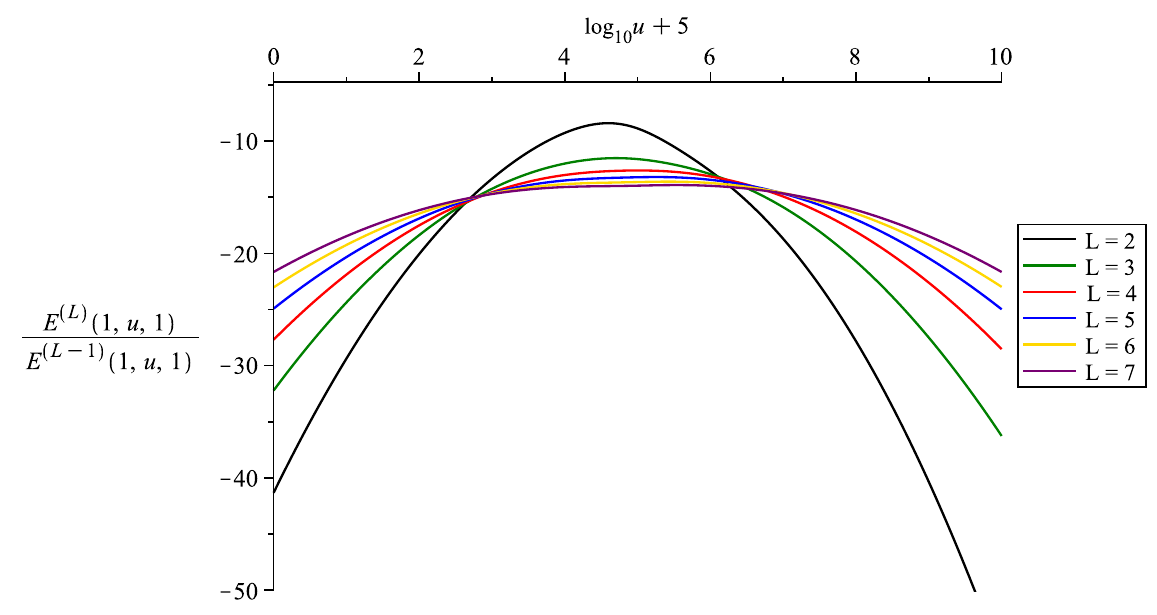}
\end{center}
\caption{$E^{(L)}(1,u,1)/E^{(L-1)}(1,u,1)$ evaluated at successive loop orders.}
\label{fig:e1u1}
\end{figure}

\begin{figure}
\begin{center}
\includegraphics[width=5.9in]{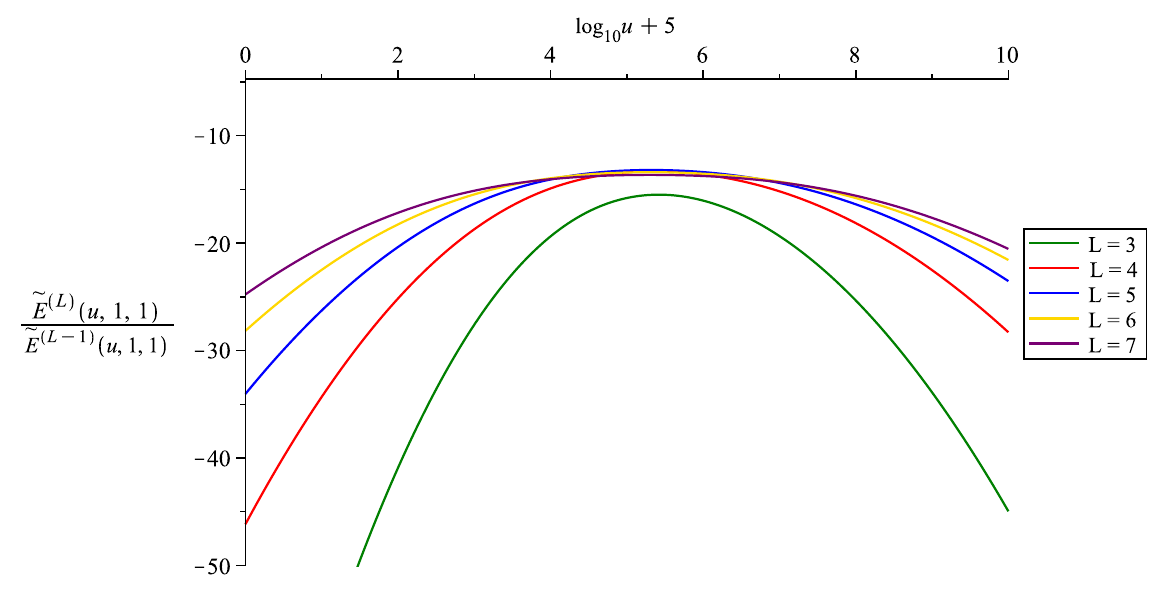}
\end{center}
\caption{$\Et^{(L)}(u,1,1)/\Et^{(L-1)}(u,1,1)$ evaluated at successive loop orders.}
\label{fig:etu11}
\end{figure}

We plot $E(u,1,1)$, $E(1,v,1)$ and $\Et(u,1,1)$ in figures \ref{fig:eu11}, \ref{fig:e1u1} and \ref{fig:etu11} respectively, through seven loops, in ratios between successive loop orders. Because $\Et^{(1)} \equiv 0$, figure \ref{fig:etu11} starts at $L=3$. Once again the functions have remarkably consistent behavior across loop orders, displaying their rapid approach for $u \sim 1$ to the radius of convergence suggested by the cusp anomalous dimension.

\vfill\eject

\vfill\eject

\vfill\eject


\section{Conclusions}\label{sec:Conclusions}

In this work, we have bootstrapped the seven-loop six-particle NMHV amplitude in planar $\cN=4$ super-Yang-Mills theory. We constructed the amplitude through an ansatz in the $\cH^{\textrm{hex}}$ function space for the weight-11 triple co-products of the weight-14 functions $E^{(7)}$ and $\tilde{E}^{(7)}$. This ansatz contained $91,848$ parameters which were determined through the strict collinear and multi-Regge limits, without requiring further input from the OPE. We then checked the result using near-collinear limits from the OPE, more subleading logarithmic terms in the MRK limit, and the factorization limit of the amplitude.

We adopt a new cosmic normalization of the amplitude, derived from studies of the behavior of the amplitude in the vicinity of the origin in ref.~\cite{Basso:2020xts}. This normalization leads to a remarkable reduction in the size of the function space through a phenomenon we dub ``locking'', which fixes the relation between certain lower-weight polylogarithms multiplying even zeta values and their full-weight counterparts. We also find continued empirical evidence for the saturation of final entries of the coproducts of the amplitude, which can help constrain the ansatz for bootstrapping yet higher-loop amplitudes.

We also revisit the cross-order relation between the $(L-1)$-loop amplitude and double-coproducts of the $L$-loop amplitude, which was initially observed at six loops in ref.~\cite{Caron-Huot:2019vjl}. Our results show that this relation holds through seven loops as well, although it may fail at the next order~\cite{SongEtalPrivate}.

Our results reflect the continued simplicity of multi-loop amplitudes in planar ${\cal N}=4$ super-Yang-Mills theory -- both MHV and NMHV six-point amplitudes continue to inhabit a relatively small polylogarithmic function space, and are amenable to construction via the amplitude bootstrap.  We expect further developments to shine even more light on these amplitudes in the near future.

\vskip0.5cm
\noindent {\large\bf Acknowledgments}
\vskip0.3cm

\noindent We are grateful to Benjamin Basso, Simon Caron-Huot, Matt von Hippel, and Andrew McLeod for earlier collaboration and stimulating discussions. We also thank Oliver Schnetz, Erik Panzer, Julie Pag\`{e}s, Song He, Jirong Jing and Xiang Li for useful conversations. This research was supported by the US Department of Energy under contract DE--AC02--76SF00515. LD thanks Humboldt University Berlin and the Harvard Center for Mathematical Sciences and Applications for gracious hospitality during this project.



\providecommand{\href}[2]{#2}\begingroup\raggedright\endgroup

\end{document}